\documentclass[11pt,a4paper]{article}
\PassOptionsToPackage{hyphens}{url} % let long URLs break at hyphens
\usepackage[T1]{fontenc}
\usepackage[utf8]{inputenc}
\usepackage{lmodern}
\usepackage[margin=2.54cm]{geometry}
\usepackage{microtype}
\usepackage[font=small,labelfont=bf,margin=6pt]{caption}
\usepackage[numbers,sort&compress]{natbib}

\usepackage{authblk}
\usepackage{graphicx}
\usepackage{amsmath}
\usepackage{booktabs}
\usepackage{multirow}
\usepackage{xspace}
\usepackage{url}
\usepackage{subcaption}

\newcommand{\tflops}{TFlop/s\xspace}
\newcommand{\gflops}{GFlop/s\xspace}
\newcommand{\flopcycle}{Flop/cycle\xspace}
\newcommand{\gflopsw}{GFlop/(s\ensuremath{\cdot}W)\xspace}

\usepackage[colorlinks=true,allcolors=blue]{hyperref}
\usepackage{orcidlink}

\newenvironment{adjustwidth}[2]{}{}

\title{Evaluating Energy and Performance on a MareNostrum Partition Based on NVIDIA Grace}
\author[1,*]{Majesa~Trimmel\,\orcidlink{0000-0002-6189-2546}}
\author[1]{Fabio~Banchelli\,\orcidlink{0000-0001-9809-0857}}
\author[2]{David~Vicente\,\orcidlink{0000-0002-1584-1182}}
\author[2]{Bibek~Chapagain}
\author[3]{Filippo~Spiga\,\orcidlink{0000-0003-1448-5304}}
\author[1]{Filippo~Mantovani\,\orcidlink{0000-0003-3559-4825}}
\author[1]{Marta~Garcia-Gasulla\,\orcidlink{0000-0003-3682-9905}}
\affil[1]{Computer Sciences Department, Barcelona Supercomputing Center (BSC), 08034 Barcelona, Spain}
\affil[2]{Operations Department, Barcelona Supercomputing Center (BSC), 08034 Barcelona, Spain}
\affil[3]{NVIDIA Development UK Ltd., Cambridge CB24 6WZ, UK}
\affil[*]{Correspondence: \href{mailto:majesa.trimmel@bsc.es}{majesa.trimmel@bsc.es}}
\date{}

\begin{document}
\maketitle

\begin{abstract}
\noindent The NVIDIA Grace CPU Superchip brings a high memory bandwidth and a low power draw to Arm-based supercomputers.
Whether they lower the time and energy to solution of scientific applications at scale is still open, since published studies of Grace run on a single node or do not measure energy.
MareNostrum~5 allows a direct comparison, because it hosts a Grace partition (NGP) next to an Intel Sapphire Rapids partition (GPP) with the same energy monitoring framework.
We characterize both nodes with micro-benchmarks and run four scientific applications, Alya, GROMACS, OpenFOAM and Quantum ESPRESSO, on up to 32 nodes, measuring the energy of every run.
A Grace node sustains 2.2 times the memory bandwidth of a Sapphire Rapids node, while its measured power in the applications is 330 to 590\,W, against 690 to 940\,W.
NGP runs three of the four applications faster on few nodes but scales worse, a gap that the parallel efficiency metrics attribute mainly to communication.
On 32 nodes, GPP is faster for all four applications.
NGP needs less energy on up to 16 nodes, while GROMACS on 21 to 32 nodes and OpenFOAM on 32 nodes need a comparable energy on both partitions.
The advantages of Grace thus translate into time savings on few nodes and into energy savings that shrink as the number of nodes grows.
We also examine the effect of the CPU frequency and of the compiler.

\medskip
\noindent\textbf{Keywords:} high-performance computing; energy efficiency; energy to solution; power measurement; performance evaluation; Arm; NVIDIA Grace; Intel Sapphire Rapids; MareNostrum~5
\end{abstract}

\section{Introduction}
\label{sec:intro}

Energy has become a first-class constraint in high-performance computing (HPC).
The power budget of a large supercomputer, typically several megawatts, limits the hardware that a center can deploy.
The electricity that the system consumes also weighs on the cost of operating it.
Since 2007, the Green500 list has ranked supercomputers by their energy efficiency and not only by their peak performance~\cite{feng_green500_2007}.
This pressure is one of the reasons why HPC centers increasingly look beyond x86 processors.
Arm-based CPUs were first proposed for HPC as an energy-efficient alternative derived from mobile technology~\cite{rajovic_supercomputing_2013}.
They have since reached production supercomputers, up to the first place of the Top500 list~\cite{sato_co-design_2020}.
The NVIDIA Grace CPU Superchip is one of the latest steps along this path.

MareNostrum~5, the EuroHPC pre-exascale supercomputer hosted at the Barcelona Supercomputing Center (BSC), was designed to offer several architectures within the same system~\cite{banchelli_introducing_2026}.
Its General Purpose Partition (GPP) is based on Intel Sapphire Rapids processors.
Its Next Generation General Purpose Partition (NGP) consists of nodes that each contain one NVIDIA Grace CPU Superchip, based on the Arm Neoverse~V2 core.
The two partitions share the storage and the energy monitoring framework, Energy Aware Runtime (EAR)~\cite{corbalan_energy_2020}.
Users of MareNostrum~5 can therefore choose between two instruction set architectures within the same supercomputer.
For the same reason, the center can compare the two architectures in production conditions that are as similar as possible.

Published evaluations of Grace leave the question of energy largely open.
The first studies ran on engineering samples, whose performance could differ from that of the final product~\cite{banchelli_nvidia_2024,simakov_first_2024}.
These studies did not measure energy: at most, they estimated energy efficiency from the thermal design power (TDP) of the processors~\cite{simakov_first_2024}.
Later evaluations of production systems scale to multiple nodes, but they focus on performance and compare Grace with x86 nodes of other clusters~\cite{ruhela_performance_2024,green_evaluation_2025}.
Our preliminary study measured power on the production Grace nodes of MareNostrum~5 and found up to 3.25 times higher power efficiency than on Sapphire Rapids for floating-point and memory kernels~\cite{banchelli_cross-architecture_2026}.
A recent comparison of RISC-V, Arm and x86 processors also measured the power of Grace and Sapphire Rapids nodes~\cite{venieri_toward_2026}.
However, both studies ran on a single node.
To the best of our knowledge, no study has yet compared the energy to solution of Grace and of a contemporary x86 system for scientific applications running on multiple nodes of the same supercomputer.

This paper addresses the following research question: do the advantages that Grace shows at the component level, in memory bandwidth and in power draw, translate into a lower time and energy to solution for scientific applications?
To answer it, we follow a bottom-up approach.
First, we characterize the nodes of the two partitions with micro-benchmarks that measure floating-point throughput, memory bandwidth and latency, network performance and the effect of the CPU frequency.
Second, we run four scientific applications on the same numbers of nodes in both partitions: Alya for computational mechanics, GROMACS for molecular dynamics, OpenFOAM for computational fluid dynamics and Quantum ESPRESSO for electronic-structure calculations.
For the floating-point and memory bandwidth benchmarks and for all four applications, we also measure the energy with EAR.
GPP serves as the state-of-the-art reference throughout the paper.
We compare the two partitions node to node, because the node is the unit that users allocate and that the center accounts for.

Moving to a new architecture also raises a practical question.
A scientist who logs into NGP for the first time can choose among four compiler suites: the GNU compilers, the NVIDIA HPC compilers, the Arm Compiler for Linux and LLVM.
Earlier evaluations of Grace found that some combinations of compiler and application fail to build or to run~\cite{banchelli_nvidia_2024,green_evaluation_2025}.
We therefore complement the evaluation with a discussion of the compilers, limited to the cases in which the choice changes the results.

The main contributions of this paper are the following:
\begin{itemize}
  \item an evaluation of the NVIDIA Grace CPU Superchip in a production supercomputer that measures the energy of the floating-point and memory bandwidth benchmarks and of four scientific applications running on up to 32 nodes;
  \item a comparison with the Sapphire Rapids nodes of the same supercomputer, measured with the same monitoring framework, which reduces the differences that are not due to the node architecture;
  \item an analysis of how the CPU frequency affects the performance and the power of compute-bound and memory-bound kernels;
  \item a bottom-up analysis that tests whether the advantages measured with micro-benchmarks predict the time and energy to solution of applications, supported by efficiency metrics that explain where the differences arise;
  \item practical guidance for users on the choice of compiler on Grace.
\end{itemize}

The rest of the paper is organized as follows.
Section~\ref{sec:background} reviews Arm processors in HPC, the published evaluations of Grace and the measurement of energy in HPC systems.
Section~\ref{sec:method} describes the two partitions, the power monitoring infrastructure, the metrics and the workloads.
Section~\ref{sec:results} presents the results from micro-benchmarks to scientific applications and discusses the choice of compiler.
Section~\ref{sec:conclusion} discusses the results, states the known limitations and concludes the paper.

\section{Background and Related Work}
\label{sec:background}

This section places our work in context.
Section~\ref{sec:bg-arm} summarizes how Arm processors entered HPC.
Section~\ref{sec:bg-grace} reviews the published evaluations of the NVIDIA Grace CPU Superchip.
Section~\ref{sec:bg-energy} introduces how energy is measured on HPC systems.
The architecture of the two partitions under study is described in Section~\ref{sec:method}.

\subsection{Arm Processors in HPC}
\label{sec:bg-arm}

Arm entered HPC with the promise of energy efficiency.
The Mont-Blanc project studied whether processors designed for mobile devices could be used to build supercomputers.
It identified both their energy potential and the features that they still lacked for HPC~\cite{rajovic_supercomputing_2013}.
The first Arm processors designed for servers, such as the Cavium ThunderX2, reached a performance comparable to that of contemporary x86 processors.
They powered production systems such as Isambard and Astra~\cite{mcintosh-smith_performance_2019,hammond_astra_2018}.
Studies of ThunderX2 clusters measured both the performance and the energy consumption of HPC workloads~\cite{mantovani_performance_2020,calore_thunderx2_2020}.
The Fujitsu A64FX added the Arm Scalable Vector Extension and on-package high-bandwidth memory.
It powered Fugaku, which led the Top500 list in four consecutive editions from June 2020 to November 2021~\cite{sato_co-design_2020}, as well as smaller production clusters~\cite{banchelli_cluster_2021}.
The NVIDIA Grace CPU Superchip, based on the Arm Neoverse~V2 core, continues this line.
It is now in production in several systems, including Isambard~3, Vista and MareNostrum~5~\cite{green_evaluation_2025,ruhela_performance_2024,banchelli_introducing_2026}.

\subsection{Evaluations of the NVIDIA Grace CPU Superchip}
\label{sec:bg-grace}

Table~\ref{tab:related} summarizes the published evaluations of Grace that are closest to ours.
We describe them in order of hardware maturity and then focus on the two studies that measure power.

\begin{table*}[t]
\centering
\footnotesize
\setlength{\tabcolsep}{3pt}
\newcommand*{\rwrag}{\raggedright\hspace{0pt}}
\caption{Published evaluations of the NVIDIA Grace CPU Superchip compared with this work. ``Not reported'' means that the study neither measures nor estimates power or energy.}
\label{tab:related}
\begin{tabular}{@{}p{0.13\linewidth}p{0.11\linewidth}p{0.17\linewidth}p{0.19\linewidth}p{0.23\linewidth}p{0.06\linewidth}@{}}
\toprule
\rwrag\textbf{Study} & \rwrag\textbf{Grace hardware} & \rwrag\textbf{Reference systems} & \rwrag\textbf{Power and energy} & \rwrag\textbf{Workloads} & \textbf{Max. nodes} \\
\midrule
\rwrag Simakov et al.~\cite{simakov_first_2024} & \rwrag Engineering samples & \rwrag Sapphire Rapids (DDR5 and HBM), Ice Lake, Skylake, AMD Milan, other Arm CPUs & \rwrag Estimated from TDP & \rwrag HPCC, HPCG, GROMACS, OpenFOAM, ROMS, AI benchmark & 1 \\ \cmidrule{1-6}
\rwrag Banchelli et al.~\cite{banchelli_nvidia_2024} & \rwrag Engineering samples & \rwrag Skylake (MareNostrum~4) & \rwrag Not reported & \rwrag Alya, OpenFOAM, NEMO, LAMMPS, PhysiCell & 2 \\ \cmidrule{1-6}
\rwrag Laukemann et al.~\cite{laukemann_microarchitectural_2024} & \rwrag Test cluster (NHR@FAU) & \rwrag Sapphire Rapids, AMD Genoa & \rwrag Not reported & \rwrag In-core and memory micro-benchmarks & 1 \\ \cmidrule{1-6}
\rwrag Ruhela et al.~\cite{ruhela_performance_2024} & \rwrag Production (Vista) & \rwrag Cascade Lake, Sapphire Rapids, AMD Milan & \rwrag Not reported & \rwrag Micro-benchmarks, HPL, 11 applications & 16 \\ \cmidrule{1-6}
\rwrag Green et al.~\cite{green_evaluation_2025} & \rwrag Production (Isambard~3) & \rwrag Sapphire Rapids, AMD Milan, Genoa, Bergamo & \rwrag Not reported & \rwrag STREAM, OSU, kernels, mini-applications, applications & 16 \\ \cmidrule{1-6}
\rwrag Banchelli et al.~\cite{banchelli_cross-architecture_2026} & \rwrag Production (MareNostrum~5) & \rwrag Sapphire Rapids (DDR5 and HBM) & \rwrag Measured: CPU and socket sensors & \rwrag Floating-point and memory kernels & 1 \\ \cmidrule{1-6}
\rwrag Venieri et al.~\cite{venieri_toward_2026} & \rwrag Commercial server & \rwrag Sapphire Rapids, RISC-V SG2044 & \rwrag Measured: node (IPMI) and processor sensors, board-level power with modeled fans & \rwrag STREAM, HPL, HPL-MxP, HPCG, 4 applications & 1 \\
\midrule
\rwrag This work & \rwrag Production (MareNostrum~5) & \rwrag Sapphire Rapids, same supercomputer & \rwrag Measured with the same framework on both systems: node, CPU and DRAM & \rwrag Micro-benchmarks, 4 applications & 32 \\
\bottomrule
\end{tabular}
\end{table*}

The first evaluations used engineering samples.
Simakov et~al.\ tested the Grace CPU Superchip and the Grace Hopper Superchip with the HPCC and HPCG benchmarks, GROMACS, OpenFOAM, ROMS and a machine-learning benchmark~\cite{simakov_first_2024}.
They found that the high core count often gives a Grace node a performance similar to that of a Sapphire Rapids node with high-bandwidth memory.
They did not measure power.
Instead, they compared the TDP of the Grace CPU Superchip, 500\,W, with the almost 1\,kW drawn by a Sapphire Rapids node in a previous study of theirs.
From this comparison they estimated that Grace could be more than twice as energy efficient for some applications.
Banchelli et~al.\ evaluated five scientific applications on engineering samples of the same two superchips, using only the CPU~\cite{banchelli_nvidia_2024}.
Compared with the Skylake nodes of MareNostrum~4, Grace delivered speedups between 1.3 and 4.28 times on up to two nodes.
The study also compared the GNU, NVIDIA and Arm compilers and found combinations that failed to build or to run.
Both studies warn that the performance of the engineering samples may differ from that of the final product.

Two later studies evaluated production systems.
Ruhela et~al.\ evaluated the Grace CPU Superchip nodes of Vista, at the Texas Advanced Computing Center, with eleven applications that represent the workload of their center~\cite{ruhela_performance_2024}.
They compared them with Cascade Lake, Sapphire Rapids and AMD Milan nodes of other clusters of the same center and ran scaling tests on up to 16 nodes.
Grace was up to 5 times faster than Cascade Lake and performed about as well as Sapphire Rapids with high-bandwidth memory.
Green et~al.\ evaluated Isambard~3, a system of 384 Grace CPU Superchip nodes at the University of Bristol~\cite{green_evaluation_2025}.
They used micro-benchmarks such as STREAM and the OSU benchmarks, mini-applications and scientific applications.
They compared Isambard~3 with AMD and Intel nodes of a separate test system of two nodes per architecture and scaled up to 16 nodes on Isambard~3.
Because the other compilers caused build problems, they compared the systems using only the GNU compilers.
Neither study reports power or energy measurements.
At a lower level, Laukemann et~al.\ compared the cores and the memory hierarchy of Grace, Sapphire Rapids and AMD Genoa with micro-benchmarks and built an in-core performance model for the three architectures~\cite{laukemann_microarchitectural_2024}.
Their work explains the performance of single kernels but does not address power.

Only two studies measure power on Grace.
Our preliminary study ran floating-point and memory kernels on the production Grace nodes of MareNostrum~5 and on its Sapphire Rapids nodes, with and without high-bandwidth memory~\cite{banchelli_cross-architecture_2026}.
At that time, EAR was not yet deployed on the Grace nodes.
Power was therefore read from the CPU and socket sensors exposed by the operating system, while the power of the whole node was not accessible.
Grace reached up to 3.25 times higher power efficiency than Sapphire Rapids.
The study also reported inconsistent readings from one of the socket sensors of Grace.
It left full-node measurements and scientific applications to future work.
Venieri et~al.\ compared the RISC-V Sophgo SG2044 processor with Grace and with the same Intel Xeon Platinum 8480+ that powers GPP~\cite{venieri_toward_2026}.
They used STREAM, HPL, HPL-MxP, HPCG and four applications.
On Grace and Sapphire Rapids, they read the node power and the fan speed through IPMI and the processor power through hwmon and RAPL.
Since the RISC-V board reports its power without the fans, they modeled the fans and other auxiliary components on every system and reported a common board-level power.
All their runs used a single node, scaling from one core to the full node.

Table~\ref{tab:related} therefore shows two gaps.
The studies that measure power on Grace are limited to a single node.
The studies that scale to multiple nodes compare Grace with x86 nodes of other clusters and do not measure energy.
This paper addresses both gaps.
It measures energy with the same framework on the Grace and Sapphire Rapids nodes of the same supercomputer, from micro-benchmarks to scientific applications running on multiple nodes.

\subsection{Measuring Energy in HPC Systems}
\label{sec:bg-energy}

The energy efficiency of a supercomputer is usually expressed as the floating-point performance per watt that it achieves when running HPL, which is the metric of the Green500 list~\cite{feng_green500_2007}.
This metric describes a system at its best, but it says little about scientific applications.
For applications, the relevant quantities are the energy to solution and metrics that weigh energy against time, such as the energy-delay product (EDP)~\cite{gonzalez_energy_1996}.
A low EDP rewards configurations that are both fast and frugal.
Section~\ref{sec:method} defines the metrics used in this paper.

Energy measurements rely on sensors whose scope depends on the vendor.
On Intel processors, the Running Average Power Limit (RAPL) interface reports the energy of the CPU package and of the DRAM~\cite{khan_rapl_2018}.
On Grace, the Advanced Configuration and Power Interface (ACPI) exposes the power of the CPU, of the system I/O and of the whole socket through the Linux hwmon subsystem.
No sensor on Grace measures the memory alone~\cite{banchelli_cross-architecture_2026}.
On both architectures, the power of the whole node is available only out of band, through the baseboard management controller.
Comparisons between architectures based on processor-level sensors therefore cover different sets of components.
In addition, built-in sensors can be inaccurate or sample at a low rate~\cite{yang_accurate_2024,banchelli_cross-architecture_2026}.
System-level frameworks such as EAR collect these readings for every job and present them to users in the same way on different architectures~\cite{corbalan_energy_2020,corbalan_explicit_2021}.
In this work, we use EAR on both partitions and compare the node power that it reports, as detailed in Section~\ref{sec:method}.

\section{Methodology}
\label{sec:method}

This section describes the experimental setup of the study.
Section~\ref{sec:systems} places the two partitions within MareNostrum~5.
Section~\ref{sec:arch} describes the compute nodes of each partition and the system software.
Sections~\ref{sec:power} and~\ref{sec:metrics} present the power monitoring infrastructure and the performance and efficiency metrics.
Finally, Section~\ref{sec:workloads} describes the workloads, from micro-benchmarks to scientific applications.

\subsection{Systems and Platforms}
\label{sec:systems}
GPP has 6,408 compute nodes: 6,192 with 256\,GB of memory and 216 with 1\,TB.
A separate set of 72 nodes adds high-bandwidth memory to the same processor family.
We run our experiments only on the standard nodes with 256\,GB.
NGP has 408 compute nodes with 240\,GB of memory each, for a total of 58,752 cores.

The GPFS parallel file systems shared by the two partitions hold the user home directories and system software directories.
Therefore, the input data, the software installations and the results of our experiments reside on the same storage in both partitions.

The compute nodes of both partitions are interconnected with InfiniBand NDR200 links.
Each NGP node has a dedicated NVIDIA ConnectX-7 adapter with an NDR200 link (200\,Gb/s).

\subsection{Architectural Overview}
\label{sec:arch}

Table~\ref{tab:mn5_nodes} summarizes the configuration of the compute nodes of the two partitions.

\paragraph{GPP Node}
Each GPP node contains two Intel Xeon Platinum 8480+ processors, one per socket, with 56 cores each and a base frequency of 2.0\,GHz.
Each core has two 512-bit fused multiply-add (FMA) units, so it can execute 32 double-precision floating-point operations per cycle with AVX-512 instructions.
Each core has a private 48\,KB L1 data cache and a 2\,MB L2 cache.
The cores of a socket share a 105\,MB L3 cache.
Each socket has eight DDR5-4800 memory channels with one 16\,GB DIMM each, which gives 256\,GB and a theoretical bandwidth of 614.4\,GB/s per node.
Each socket forms one non-uniform memory access (NUMA) domain.
Two nodes are installed in one Lenovo ThinkSystem SD650~V3 tray, which is cooled by direct liquid cooling.

\paragraph{NGP Node}
The Grace CPU Superchip of each NGP node consists of two Grace CPUs on the same module, connected by NVLink-C2C.
Each Grace CPU has 72 Neoverse~V2 cores, which implement the Armv9 architecture, with a nominal frequency of 3.1\,GHz.
Each core has four 128-bit vector pipelines that execute both NEON and SVE2 instructions, so it can execute 16 double-precision floating-point operations per cycle with FMA instructions.
Each core has a private 64\,KB L1 data cache and a 1\,MB L2 cache.
The cores of each CPU share a 114\,MB L3 cache.
Each Grace CPU has 120\,GB of LPDDR5X memory placed on the same module as the processor.
As in GPP, the node exposes two NUMA domains, one per Grace CPU.
Four NGP nodes, each occupying half the width of the chassis, are installed in one GIGABYTE H263-V60-AAW1 2U server.
Unlike GPP, the NGP nodes are air-cooled.
Each NGP node also has an 800\,GB NVMe drive for local storage.

\paragraph{Differences Between Nodes}
The two nodes differ in several aspects that are relevant to the results of Section~\ref{sec:results}.
NGP has more cores per node than GPP (144 against 112), but each core has half the floating-point width of a Sapphire Rapids core.
Per cycle, a GPP node can therefore execute 1.56 times more double-precision operations than an NGP node (3,584 against 2,304\,\flopcycle).
Because the CPU frequency depends on the type of instruction and on the load, Table~\ref{tab:mn5_nodes} reports the theoretical peak in \flopcycle.
Section~\ref{sec:results} measures the sustained frequency.
NGP offers a higher theoretical memory bandwidth per node than GPP (1,092.7 against 614.4\,GB/s), but less memory per core (1.7 against 2.3\,GB).

\begin{table}[t]
\centering
\footnotesize
\setlength{\tabcolsep}{3.5pt}
\caption{Node configurations of the MareNostrum~5 partitions.}
\label{tab:mn5_nodes}
\begin{tabular}{@{}lll@{}}
\toprule
 & \textbf{NGP} & \textbf{GPP} \\
\midrule
\multicolumn{3}{@{}l}{\emph{Processor}} \\
\quad CPU                 & NVIDIA Grace     & Xeon Platinum 8480+ \\
\quad ISA                 & Armv9            & x86-64 \\
\quad Core                & Neoverse V2      & Sapphire Rapids \\
\quad Nominal frequency   & 3.1\,GHz         & 2.0\,GHz \\
\quad SIMD FMA pipelines  & 4 x 128\,bit & 2 x 512\,bit \\
\quad FP64 \flopcycle/core & 16              & 32 \\
\quad Peak FP64 / node    & 2,304\,\flopcycle & 3,584\,\flopcycle \\
\midrule
\multicolumn{3}{@{}l}{\emph{Node}} \\
\quad Sockets x CPUs & 1 x 2   & 2 x 1 \\
\quad Cores (CPU/node)    & 72 / 144         & 56 / 112 \\
\quad NUMA domains        & 2                & 2 \\
\quad Nodes               & 408              & 6,192 \\
\midrule
\multicolumn{3}{@{}l}{\emph{Memory hierarchy}} \\
\quad L1D / L2 (per core) & 64\,KB / 1\,MB   & 48\,KB / 2\,MB \\
\quad L3 (per CPU)        & 114\,MB          & 105\,MB \\
\quad Memory / node       & 240\,GB LPDDR5X  & 256\,GB DDR5-4800 \\
\quad Bandwidth / node    & 1,092.7\,GB/s & 614.4\,GB/s \\
\midrule
\multicolumn{3}{@{}l}{\emph{System}} \\
\quad Network             & IB NDR200        & IB NDR200 \\
\quad Network bw. / node  & 25\,GB/s         & 25\,GB/s (shared) \\
\quad Local storage       & 800\,GB NVMe     & NVMe \\
\quad Cooling             & Air              & Direct liquid \\
\quad Chassis             & GIGABYTE H263-V60 & Lenovo SD650~V3 \\
\quad Nodes per chassis   & 4 (2U)           & 2 (1U tray) \\
\quad OS                  & RHEL 9.6         & RHEL 9.6 \\
\quad Page size           & 64\,KB           & 4\,KB \\
\bottomrule
\end{tabular}
\end{table}

\paragraph{System Software}
Both partitions run Red Hat Enterprise Linux 9.6 with a Linux 5.14 kernel.
The NGP kernel uses 64\,KB memory pages, while the GPP kernel uses the default 4\,KB pages.
Software is provided through environment modules.
Table~\ref{tab:software} lists the compilers and MPI implementations that we use on each partition.
On NGP, we use the four compiler suites mentioned in Section~\ref{sec:intro}: GCC, the NVIDIA HPC SDK, LLVM and the Arm Compiler for Linux.
On GPP, we use GCC and the Intel oneAPI compilers. Since GCC~14.2 is not available on GPP, the GCC runs on GPP use GCC~12.3, so the GCC versions of the two partitions differ.
To collect hardware counters and efficiency metrics, we use PAPI and TALP on both partitions, as described in Section~\ref{sec:metrics}.
For the frequency study in Section~\ref{sec:res_freq}, we read the sustained CPU frequency with the Linux \texttt{perf} tool.

\begin{table}[t]
\centering
\footnotesize
\caption{Compilers and MPI implementations used on each partition.}
\label{tab:software}
\begin{tabular}{@{}lll@{}}
\toprule
 & \textbf{Compiler} & \textbf{MPI} \\
\midrule
\multirow{4}{*}{NGP} & GCC 14.2.0                     & Open MPI 4.1.6 \\
                     & NVIDIA HPC SDK 24.11           & NVIDIA HPC SDK 24.11 \\
                     & LLVM 20.1.8                    & Open MPI 4.1.6 \\
                     & Arm Compiler for Linux 24.10.1 & MPICH 4.3.0 \\
\midrule
\multirow{2}{*}{GPP} & GCC 12.3.0                     & Open MPI 4.1.6 \\
                     & Intel oneAPI 2023.2.0          & Intel MPI (oneAPI 2023.2.0) \\
\bottomrule
\end{tabular}
\end{table}

\subsection{Power Monitoring}
\label{sec:power}

\paragraph{Energy Aware Runtime}
Power and energy are measured with the Energy Aware Runtime (EAR) framework~\cite{corbalan_energy_2020,corbalan_explicit_2021}, which is deployed on both partitions.
Of the services that EAR offers, namely application energy optimization, job and node monitoring and cluster power management, this study relies only on the job monitoring, which is enabled through the SLURM plugin of EAR.
With this monitoring policy, EAR records the power without changing the CPU frequency.
Once loaded through the PMPI interface, the EAR library intercepts the MPI calls of a job and uses them to detect the iterative regions of the application.
For applications without MPI, EAR instead samples the metrics periodically, so that the power of all domains is recorded in the same way.
While the job runs, EAR records the power of three domains in the same way on both partitions, namely the whole node, the CPUs and the DRAM.
The sources of these readings, however, depend on the hardware of each partition.
On GPP, the node power is read out of band from the baseboard management controller through IPMI and averaged over 10\,s.
On NGP, EAR also reports a node power, but this value covers only the Grace CPU Superchip module (see the idle power below and Section~\ref{sec:limitations}).
The CPU and DRAM power, in contrast, come from vendor-specific interfaces.

On GPP, these values are read from the RAPL counters, which are updated about every millisecond~\cite{khan_rapl_2018}.
For each of the two sockets, RAPL reports the energy of the CPU package (PCK) and of the DRAM attached to it, so that the DRAM power is measured separately from the CPUs.

On NGP, the same values come from the ACPI power meter interface, which the Linux hwmon subsystem exposes through sysfs and which reports the average power over the past 50\,ms by default~\cite{nvidia_grace_power}.
For each of the two Grace CPUs, this interface provides three sensors, which measure the power of the CPU, the power of the system I/O and the total power, which also includes the DRAM and the regulator loss.
Unlike on GPP, no sensor measures the DRAM alone.
EAR therefore derives the DRAM power of NGP by subtracting the CPU and system I/O power from the total power, so that this value also contains the regulator loss.

Since the node power has the coarsest resolution of all domains and the CPU and DRAM values require an aggregation of at least about 2\,s to avoid overestimated readings, most experiments run for at least 10\,s, so that each measurement covers at least one full node-power sample.
Only the FPU-$\mu$Kernel steps on GPP are shorter, with 8 to 11\,s, so that each of their points rests on about one node-power sample.

\paragraph{Energy Metrics}
The power measurements serve as the basis for five energy metrics.
The \emph{node power} is the average power drawn by a node during the run, given in W.
It is reported together with its split into CPU, DRAM and the rest of the node.
The \emph{energy efficiency} relates the floating-point throughput to the node power and is given in GFlop/(s$\cdot$W), which is equivalent to GFlop/J.
Analogously, the \emph{memory energy efficiency} relates the sustained memory bandwidth to the node power and is given in GB/(s$\cdot$W).
For both metrics, a higher value indicates that the node performs more work per unit of energy.
The \emph{energy to solution} $E$ is the energy consumed by all nodes of a job until it completes, given in MJ.
Since a lower energy can also result from a slower execution at reduced power, the \emph{energy-delay product}, $\mathit{EDP} = E \cdot T$ with the execution time $T$, weighs energy against time~\cite{gonzalez_energy_1996}.
It is given in GJ$\cdot$s.
A lower value indicates a configuration that is both fast and energy efficient.

\paragraph{Idle Power}
Table~\ref{tab:node_power} reports the power of an idle node of each partition, measured by EAR as the median of five runs of a job that only executes \texttt{sleep}.
An idle NGP node draws 154.5\,W, about 2.6 times less than an idle GPP node with 395.8\,W.
Most of the difference comes from the CPUs, which draw 100.8\,W on NGP against 290.3\,W on GPP, where both values include the two CPUs of a node.
The DRAM values of the two partitions, however, cannot be compared directly.
On GPP, RAPL reports the power of the DRAM alone, 6.9\,W.
On NGP, no sensor measures the DRAM alone, since the power reported for each Grace CPU includes the CPU, the DRAM and the regulator loss, which accounts for 15\% of the TDP power limit~\cite{nvidia_grace_power}.
NVIDIA instead provides coefficients to estimate the DRAM power from the memory traffic, which give only 2.3\,W for an idle node.
Since EAR derives the DRAM power of NGP by subtraction (Section~\ref{sec:power}), most of the 44.5\,W reported as DRAM is regulator loss rather than memory power.

\begin{table}[t]
\centering
\footnotesize
\caption{Idle power of one node, split by components, in W. On GPP, the CPU column is the package power. The last column is the DRAM power of NGP estimated from the memory traffic with the coefficients provided by NVIDIA~\cite{nvidia_grace_power}.}
\label{tab:node_power}
\begin{tabular}{@{}lrrrr@{}}
\toprule
 & \textbf{Node} & \textbf{CPU} & \textbf{DRAM} & \textbf{DRAM (est.)} \\
\midrule
NGP & 154.5 & 100.8 & 44.5 & 2.3 \\
GPP & 395.8 & 290.3 &  6.9 & --  \\
\bottomrule
\end{tabular}
\end{table}

\subsection{Efficiency Metrics}
\label{sec:metrics}

As an important part of the evaluation relies on production HPC codes and use cases, we complement the performance measurements with the efficiency metrics developed by the Performance Optimisation and Productivity (POP) Centre of Excellence~\cite{garcia-gasulla_generic_2020}. These metrics help identify the main sources of efficiency loss in parallel applications, providing further insight into the performance achieved on the evaluated platforms and the differences between them.

\begin{figure}[h]
    \centering
    \includegraphics[width=0.85\columnwidth]{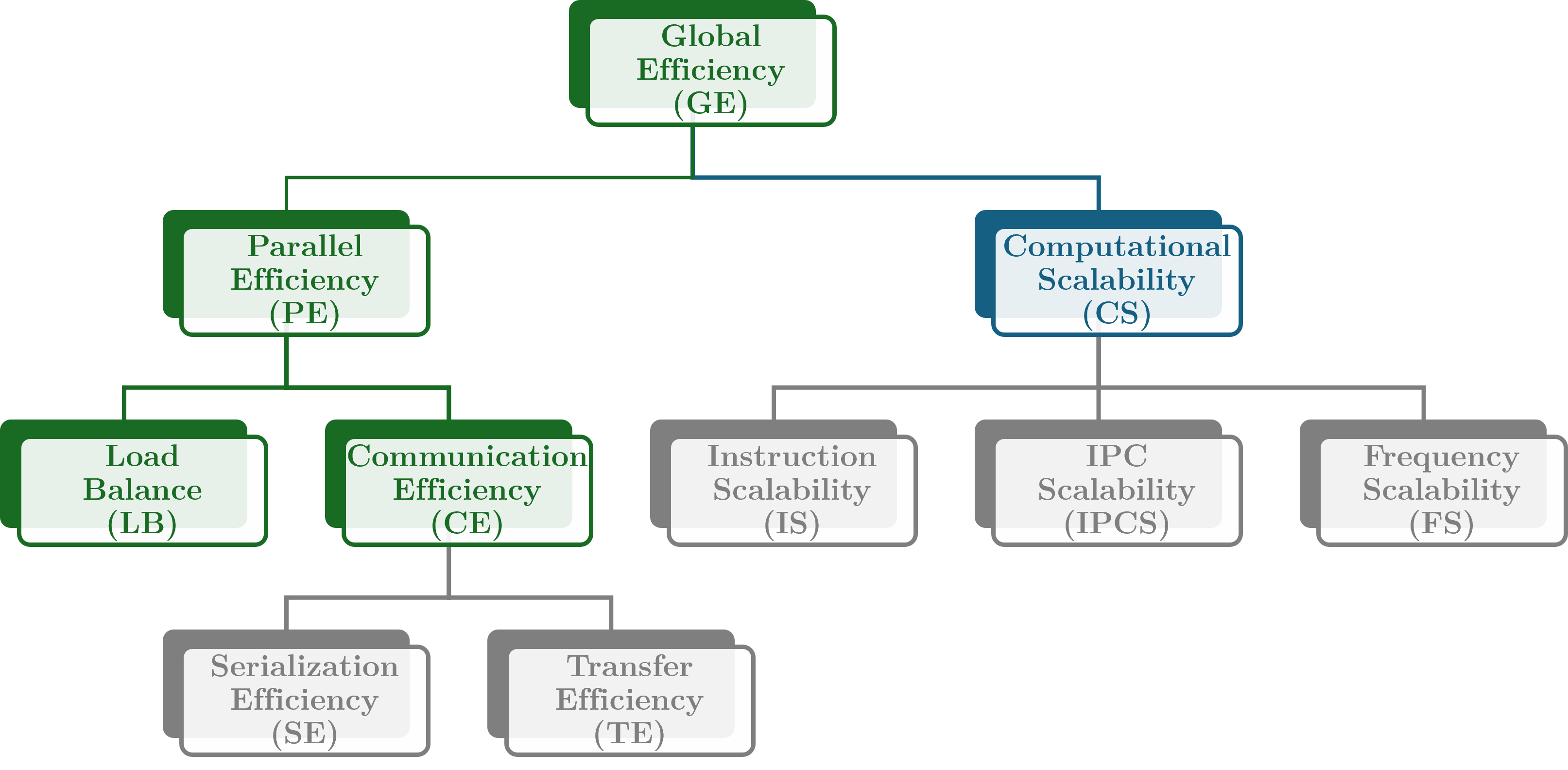}
    \caption{Hierarchy of the efficiency metrics collected with TALP: parallel efficiency metrics in green, computational scalability metrics in blue, metrics in the model but not used in the paper in gray.}
    \label{fig:talp}
\end{figure}

Figure~\ref{fig:talp} illustrates the hierarchy of the high-level POP efficiency metrics. The metrics form a tree in which each parent metric is the product of its children. The root, global efficiency, has two main branches. Parallel efficiency (green) quantifies the losses associated with parallel execution. Computational scalability (blue) captures changes in the computational work as the number of processes increases. The figure also shows, in gray, metrics that are part of the model but are not considered in this paper.

In Section~\ref{sec:results}, we focus on three metrics: load balance, communication efficiency and computational scalability. All three are higher-is-better metrics and are derived from the elapsed execution time $T$ and the \emph{useful time} $U_p$ of each MPI process $p$, defined as the time spent computing outside MPI calls:

\begin{equation}
\label{eq:talp}
\mathit{LB} = \frac{\operatorname{avg}_p U_p}{\max_p U_p}, \qquad
\mathit{Comm} = \frac{\max_p U_p}{T}, \qquad
\mathit{Comp}_{\mathit{Scal}} = \frac{\sum_p U_p^{\mathrm{ref}}}{\sum_p U_p}.
\end{equation}

The \emph{Load Balance} ($\mathit{LB}$) identifies the efficiency lost due to one process computing more than the others.

The \emph{Communication Efficiency} ($\mathit{Comm}$) is the efficiency loss due to the communications not being instantaneous and the chains of dependencies among different processes.

The \emph{Computational Scalability} ($\mathit{Comp}_{\mathit{Scal}}$) compares the total useful time of the evaluated run with that of a reference run, typically the run using the fewest processes. For a fixed problem size, the ideal value is 1, indicating that the total computational work remains unchanged as the number of processes increases. Values below 1 indicate an increase in total computational work, for example due to replicated computations. Conversely, values above 1 indicate a reduction in computational work, which may occur, for instance, when a larger number of processes allows data to fit better in cache.

We collect the efficiency metrics over the whole execution with Tracking Application Live Performance (TALP)~\cite{lopez_talp_2021}, a lightweight library that works at run time.

\subsection{Workloads}
\label{sec:workloads}

The evaluation combines synthetic micro-benchmarks with scientific applications, which characterize the two partitions at complementary levels.
The micro-benchmarks stress individual components of the node, such as the floating-point units, the memory hierarchy and the network.
They thereby isolate the architectural characteristics that determine the peak performance and the system-level behavior of each partition.
Section~\ref{sec:low-level-bench} describes each micro-benchmark together with the parameters used for its runs.
To study the effect of the CPU frequency, the FPU-$\mu$Kernel and STREAM additionally run on full nodes at frequencies set through SLURM, namely 0.1, 0.5, 1.0, 1.5, 2.0, 2.5, 3.0 and 3.42\,GHz on NGP and 0.8, 1.0, 1.5, 2.0, 2.5, 3.0, 3.5 and 3.8\,GHz on GPP.
All other runs use the default frequency settings of each partition, with turbo enabled on GPP.

Whether the characteristics measured by the micro-benchmarks translate into the performance of real workloads is then assessed with four production applications from three scientific domains, namely computational mechanics (Alya and OpenFOAM), molecular dynamics (GROMACS) and electronic-structure calculations (Quantum ESPRESSO).
All four are parallelized with MPI, GROMACS also with OpenMP.
Their strong scaling shows how effectively each partition turns additional resources into shorter execution times and how this affects the energy to solution.
Each application is built with every compiler available on the respective partition (Table~\ref{tab:software}).
For the comparison between the partitions, the main results use the GCC builds on both partitions, while Section~\ref{sec:res_compiler} discusses the results of the other compilers.
We keep the builds as similar as possible on both partitions, but enable the SIMD extensions of each target architecture and the optimized libraries that users of each partition would typically load, wherever this reflects how the application is built for production use.
We resolve the dependencies of each application with the modules installed on each partition, as a developer or domain scientist who logs into a new machine would do.
Each application runs on 1, 2, 4, 8, 16, 21, 27 and 32 nodes of both partitions (Alya from 8 nodes on), using all 144 cores of an NGP node and all 112 cores of a GPP node.
The node counts of 21 and 27 complement the powers of two, since 21 NGP nodes and 27 GPP nodes provide the same number of cores (3,024) and thus allow a comparison at equal core count in addition to the comparison at equal node count.
For each application, Section~\ref{sec:apps} gives the version, the input and the numbers of MPI processes and OpenMP threads.

Each micro-benchmark configuration is repeated five times and each application configuration three times.
The applications run in three separate sets of jobs: the execution times come from runs without instrumentation, the power and energy from runs with EAR and the efficiency metrics from runs with TALP.
The energy to solution and the EDP therefore use the execution time of the EAR runs.
The plots show the median of these repetitions with error bars from the minimum to the maximum.
The text additionally reports the standard deviation where the variation between runs is large.

\subsubsection{Low-Level Benchmarks}
\label{sec:low-level-bench}
\paragraph{FPU-$\mu$Kernel}
The FPU-$\mu$Kernel is part of uKernel, a small framework of the SDV-CAB benchmark suite\footnote{\url{https://gitlab.bsc.es/benchmarks/sdv-cab}} developed at the Barcelona Supercomputing Center.
Most kernels are written in assembly for a specific instruction set, so that the compiler cannot alter the measured instruction sequence.
The kernels used in this study execute a loop of fused multiply-add instructions without data dependencies between them, which keeps all floating-point pipelines of a core busy and thus approaches its theoretical peak.
Separate kernels exist for scalar instructions and for each vector extension, namely NEON and SVE on NGP and AVX2 and AVX-512 on GPP, each in single and double precision.
The kernel runs with one thread per core on 1 up to all cores of a node.

\paragraph{STREAM}
\label{sec:stream}
STREAM\footnote{\url{https://www.cs.virginia.edu/stream/}}~\cite{mccalpin_memory_1995} measures the sustained bandwidth from main memory with four simple vector kernels, namely Copy, Scale, Add and Triad.
Each kernel sweeps linearly through long arrays of double-precision values stored contiguously in memory and performs almost no computation per byte, which makes it heavily memory bound.
For the result to reflect main memory rather than the caches, the size of each array must be chosen so that it is at least four times the combined last-level cache of the node.
Following the NVIDIA Grace benchmarking guide~\cite{nvidia_grace_benchmarking}, each array on NGP holds 120 million elements per Grace CPU, or 240 million on a full node, while on GPP it holds 220 million elements.
With 5.4\,GiB on NGP and 4.9\,GiB on GPP for all three arrays, a single array exceeds the last-level cache by more than eight times on both partitions.
The benchmark is parallelized with OpenMP and runs with one thread per core, with the threads pinned through the environment variables \texttt{OMP\_PROC\_BIND} and \texttt{OMP\_PLACES}. Each kernel is repeated several times within a run and the best result is reported.
Section~\ref{sec:results} reports the results of the Triad kernel, $a_i = b_i + q\,c_i$, as representative of the four kernels.

\paragraph{LMbench}
LMbench\footnote{\url{https://lmbench.sourceforge.net/}}~\cite{mcvoy_lmbench_1996} is a suite of portable micro-benchmarks for system performance analysis.
Of these, the present study employs \texttt{lat\_mem\_rd}, which measures the load latency of the cache hierarchy.
The benchmark builds a chain of pointers through an array and traverses it in a dependent pointer chase, so that each load can only start once the previous one has completed.
As the array size increases from 512\,B to 5\,MB, the working set successively exceeds the L1 and L2 caches and reaches into the L3 cache.
In addition, strides of 16, 32, 64, 128 and 256\,B between consecutive pointers determine how many accesses fall into the same cache line.
The resulting latency is reported in cycles at the default frequency of each partition.

\paragraph{OSU Micro-Benchmarks}
The OSU Micro-Benchmarks\footnote{\url{https://mvapich.cse.ohio-state.edu/benchmarks/}}, version 7.5.3, evaluate the performance of MPI communication by means of point-to-point, collective and one-sided tests.
Of these, the present study employs the point-to-point and collective tests, which are executed with one MPI process per node in order to characterize the inter-node network independently of intra-node communication.
The point-to-point tests involve two nodes and span message sizes from 1\,B to 4\,MiB.
In \texttt{osu\_latency}, each message is returned to its sender and the benchmark reports the average one-way latency.
In contrast, \texttt{osu\_bw} transmits a window of consecutive messages before awaiting a reply, thereby determining the sustained bandwidth of the link.
The collective tests \texttt{osu\_alltoall}, \texttt{osu\_alltoallv} and \texttt{osu\_allreduce} extend the analysis to 2 to 32 nodes and report the average latency of the respective blocking MPI operation.
Each test is performed with every MPI implementation listed in Table~\ref{tab:software}.

\subsubsection{Scientific Applications}
\label{sec:apps}
\paragraph{Alya}
Alya\footnote{\url{https://alya.gitlab.bsc.es/alya/alya}}~\cite{vazquez_alya_2016} is a multiphysics code developed at the Barcelona Supercomputing Center, written in Fortran and parallelized using MPI.
It discretizes the governing equations with the finite element method on unstructured meshes, so that each time step consists of assembling the element contributions into sparse linear systems and solving these systems iteratively.
Both phases access memory indirectly through the mesh connectivity, which limits data reuse in cache and makes the code mainly memory bound.
The selected input simulates the airflow and the transport of particles in the human airways for 100 time steps and has already been used to evaluate MareNostrum~5~\cite{banchelli_introducing_2026}.
Its initial mesh of 45.3 million elements is refined once at the start of the run, leading to a final mesh of 362 million elements.
Due to the size of this mesh, the scaling study starts from 8 nodes.
Alya is built from commit 9aa3ae00ce of June 2024 and runs with one MPI process per core, i.e., 144 processes per node on NGP and 112 on GPP.

\paragraph{GROMACS}
GROMACS\footnote{\url{https://gitlab.com/gromacs/gromacs}}~\cite{abraham_gromacs_2015,pall_heterogeneous_2020} is a molecular dynamics package written in C++ that integrates Newton's equations of motion for systems of up to millions of particles.
Most of its run time is spent computing the short-range forces between neighboring particles, for which GROMACS provides kernels written with SIMD instructions for each architecture.
Since these kernels perform many operations on data that mostly resides in cache, the code is compute bound and benefits from wide vector units.
We use GROMACS 2026.1 with the lignocellulose-rf input of the Unified European Application Benchmark Suite (UEABS)\footnote{\url{https://repository.prace-ri.eu/git/UEABS/ueabs/-/tree/master/gromacs}}, which models cellulose and lignocellulosic biomass in water with 3.3 million atoms.
Its long-range electrostatics are approximated with a reaction field, which avoids the global communication of Fourier-based methods and leaves the exchange of data between neighboring domains as the main communication cost.
Each run computes 200,000 time steps, with dynamic load balancing disabled to reduce the variation between runs.
The simulations use 72 MPI processes per node on NGP and 56 on GPP, with two OpenMP threads per process, one per core.
Their performance is reported as nanoseconds of simulated time per day (ns/day).

\paragraph{OpenFOAM}
OpenFOAM\footnote{\url{https://develop.openfoam.com/Development/openfoam}}~\cite{weller_tensorial_1998} is an open-source C++ library for computational fluid dynamics (CFD), which provides a collection of solvers for different flow problems.
In contrast to the finite elements of Alya, it is based on the finite volume method, where the flow is described by the fluxes between neighboring cells.
The domain is decomposed into one subdomain per MPI process.
Most of the run time is spent in iterative linear solvers.
These solvers use every matrix coefficient loaded from memory in only a few floating-point operations, which makes OpenFOAM memory bound as well.
The experiments use OpenFOAM v2506 with the conicalDiffuser case of the OpenFOAM HPC Technical Committee\footnote{\url{https://develop.openfoam.com/committees/hpc/-/tree/develop/incompressible/simpleFoam/conicalDiffuser}}, which simulates the swirling flow through the ERCOFTAC conical diffuser on a hexahedral mesh of 100 million cells.
Before the simulation, the flow is initialized with potentialFoam and the mesh is renumbered to improve data locality.
The steady-state solver simpleFoam then runs for 200 time steps, with one MPI process per core as for Alya.

\paragraph{Quantum ESPRESSO}
Quantum ESPRESSO\footnote{\url{https://gitlab.com/QEF/q-e}}~\cite{giannozzi_quantum_2009,giannozzi_advanced_2017} is a suite of codes for electronic-structure calculations based on density functional theory (DFT), written mainly in Fortran and parallelized with MPI and OpenMP~\cite{giannozzi_quantum_2020}.
It represents the electronic wave functions in a plane-wave basis and repeatedly transforms them between real and reciprocal space, which requires a large number of three-dimensional fast Fourier transforms (FFTs).
This leads to a mixed computational profile, because the dense linear algebra applied to the wave functions is compute bound, while the FFTs depend on the memory bandwidth and, when distributed over many processes, on all-to-all communication.
We use pw.x from version 7.0 with the Ta2O5 input of UEABS\footnote{\url{https://repository.prace-ri.eu/git/UEABS/ueabs/-/tree/master/quantum_espresso}}, a self-consistent field calculation of a tantalum oxide system with 96 atoms, a plane-wave cutoff of 130\,Ry and 26 k-points.
Our build of pw.x does not enable OpenMP.
Each run uses 36 MPI processes per node on NGP and 28 on GPP, with four cores per process.

\section{Results}
\label{sec:results}

\subsection{Low-Level Benchmarks}
\label{sec:res_lowlevel}

This section characterizes the nodes of the two partitions with micro-benchmarks, which cover the floating-point throughput, the memory hierarchy, the network and the effect of the CPU frequency.
The results provide the basis for interpreting the performance and energy consumption of the scientific applications in Section~\ref{sec:res_apps}.

\subsubsection{Floating-Point Throughput}
\label{sec:res_fpu}

\begin{figure}[htbp]
    \centering
    \includegraphics[width=\linewidth]{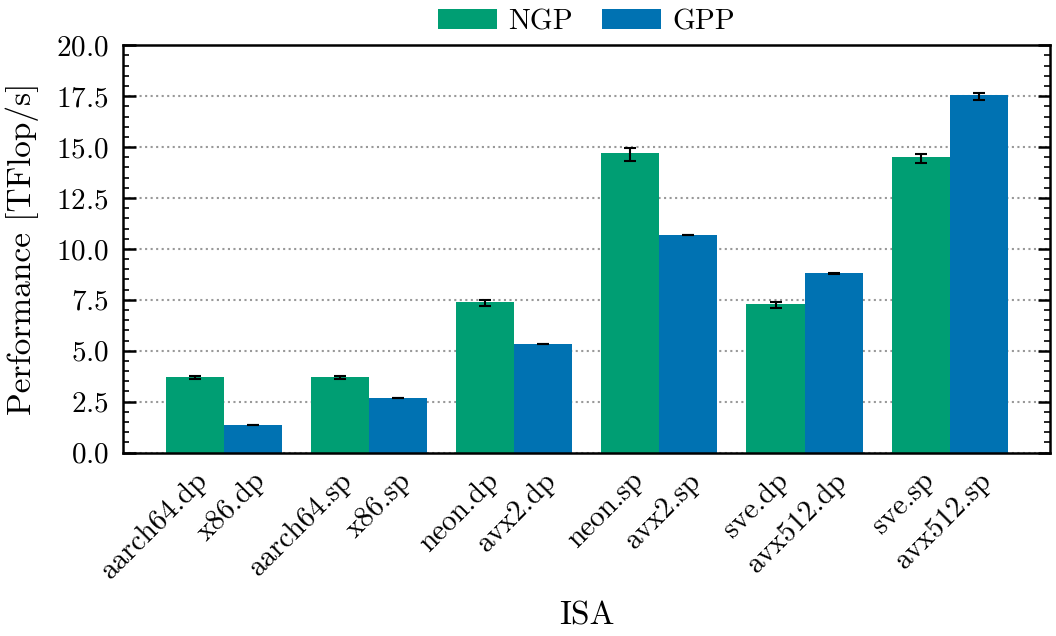}
    \caption{Floating-point throughput of a full node per instruction set extension, in double (dp) and single (sp) precision.}
    \label{fig:fpu_kernels}
\end{figure}

Figure~\ref{fig:fpu_kernels} and Table~\ref{tab:fpu_core_node} present the floating-point throughput of the FMA kernels for each instruction set extension, both on a single core and on a full node.
On a single core, NGP outperforms GPP with scalar instructions, reaching 26.4 against 12.0\,\gflops in double precision.
Its 128-bit NEON and SVE units still exceed AVX2 by about 10\%.
Only with AVX-512 does a single GPP core pull ahead, with 79.6 against 52.2\,\gflops in double precision, 1.52 times the throughput of SVE.
These values also reveal the frequency at which each kernel runs.
With 16 double-precision operations per cycle, the SVE kernel on NGP corresponds to about 3.3\,GHz.
Its scalar and NEON kernels yield the same frequency.
On GPP, the scalar and AVX2 kernels likewise run at about 3.0\,GHz, whereas the AVX-512 kernel reaches only about 2.5\,GHz, which reflects the lower frequency that Sapphire Rapids applies to AVX-512 instructions.

\begin{table}[htbp]
    \centering
    \footnotesize
    \caption{FPU micro-kernel performance in \gflops on one core and on the full node for different instruction set extensions in double (DP) and single (SP) precision.}
    \label{tab:fpu_core_node}
    \begin{tabular}{@{}llrrlrr@{}}
        \toprule
        & \multicolumn{3}{c}{\textbf{NGP}} & \multicolumn{3}{c}{\textbf{GPP}} \\
        \cmidrule(lr){2-4} \cmidrule(lr){5-7}
        \textbf{Prec.} & \textbf{ISA} & \textbf{1 core} & \textbf{144 cores} & \textbf{ISA} & \textbf{1 core} & \textbf{112 cores} \\
        \midrule
        \multirow{3}{*}{DP}
            & Scalar         & 26.4  & 3,716.4  & Scalar         & 12.0  & 1,335.7  \\
            & NEON (128 bit) & 53.0  & 7,412.7  & AVX2 (256 bit) & 47.8  & 5,335.4  \\
            & SVE (128 bit)  & 52.2  & 7,303.8  & AVX-512        & 79.6  & 8,795.0  \\
        \midrule
        \multirow{3}{*}{SP}
            & Scalar         & 26.3  & 3,732.7  & Scalar         & 23.9  & 2,671.9  \\
            & NEON (128 bit) & 104.1 & 14,720.7 & AVX2 (256 bit) & 95.5  & 10,671.1 \\
            & SVE (128 bit)  & 104.8 & 14,529.6 & AVX-512        & 159.2 & 17,560.9 \\
        \bottomrule
    \end{tabular}
\end{table}

On a full node, the higher core count of NGP adds to these differences.
NGP is 2.78 times faster than GPP with scalar instructions and about 1.4 times faster with NEON compared with AVX2, whereas GPP leads only with AVX-512, by a factor of about 1.2 in both precisions.
NEON and SVE reach practically the same throughput, since both execute on the same four 128-bit pipelines.
Both partitions scale almost linearly from one core to a full node.
On NGP, the SVE throughput per core decreases by only 3\%, so that the full node reaches 7.30\,\tflops in double precision, slightly above the 7.1\,\tflops that NVIDIA advertises for the Grace CPU Superchip~\cite{nvidia_grace_blog}.
With 2,304\,\flopcycle per node (Table~\ref{tab:mn5_nodes}), this throughput corresponds to a sustained frequency of 3.17\,GHz, which matches the 3.15\,GHz measured in Section~\ref{sec:res_freq}.
On GPP, the 8.80\,\tflops of AVX-512 with 3,584\,\flopcycle correspond to about 2.45\,GHz, in line with the sustained AVX-512 frequency measured there.

\begin{figure}[htbp]
\begin{adjustwidth}{-\extralength}{0cm}
    \centering
    \begin{minipage}[t]{0.49\linewidth}
        \centering
        \includegraphics[width=\linewidth]{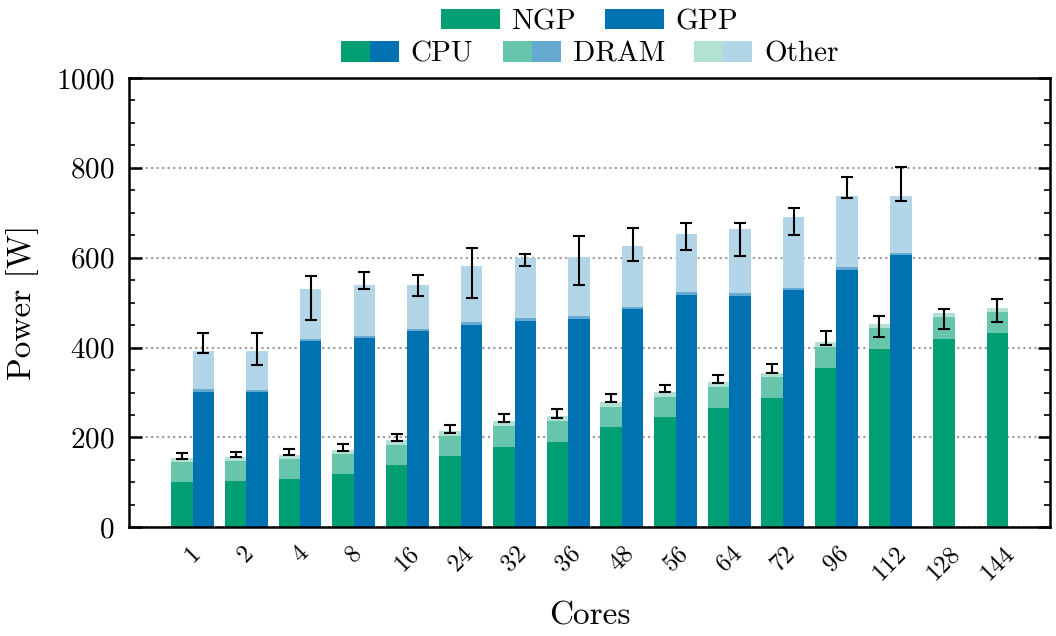}
        \caption{Node power of the FMA kernel (SVE on NGP, AVX-512 on GPP, double precision) as a function of the number of active cores, split into CPU, DRAM and the rest of the node.}
        \label{fig:fpu_power}
    \end{minipage}\hfill
    \begin{minipage}[t]{0.49\linewidth}
        \centering
        \includegraphics[width=\linewidth]{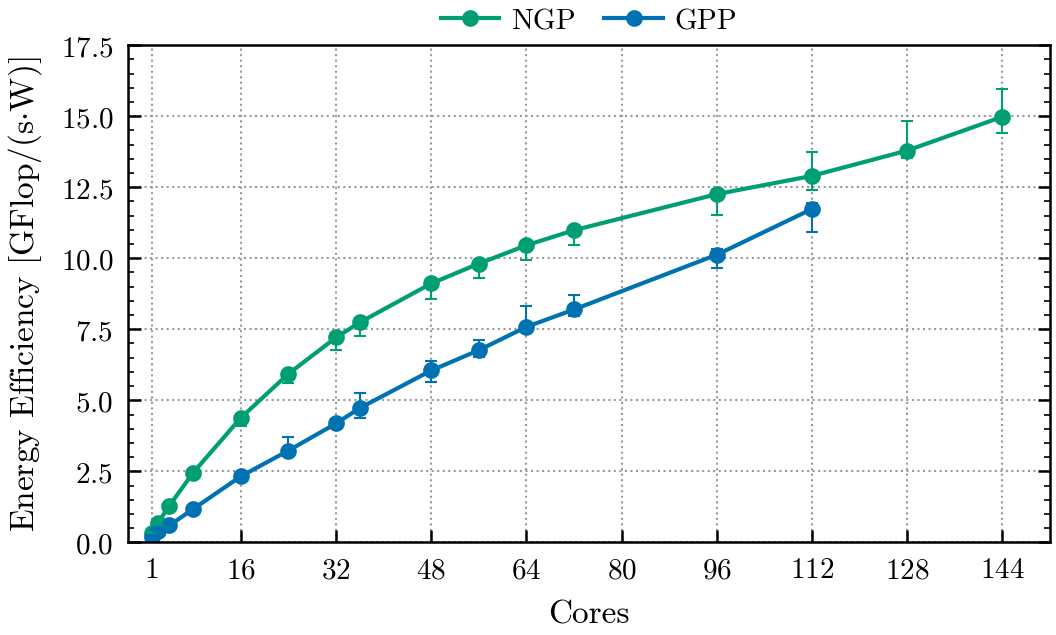}
        \caption{Energy efficiency of the FMA kernel (SVE on NGP, AVX-512 on GPP, double precision) as a function of the number of active cores.}
        \label{fig:fpu_ee}
    \end{minipage}
\end{adjustwidth}
\end{figure}

Figure~\ref{fig:fpu_power} shows the node power while the kernel runs on an increasing number of cores.
The power of NGP grows gradually, from 153\,W with one core to 489\,W with 144 cores.
GPP, in contrast, already draws 393\,W with one or two active cores, jumps to 530\,W with four cores and then rises steadily to 738\,W with 112 cores.
Most of this difference originates from the CPUs, which draw 302\,W on GPP with a single active core, against 100\,W on NGP.
From one core to a full node, however, both partitions add a similar amount of CPU power, about 330\,W on NGP and 300\,W on GPP, so that the gap stems mainly from the higher base power of GPP.
The rest of the node contributes between 8 and 11\,W on NGP but between 86 and 158\,W on GPP.
The DRAM power stays almost constant on both partitions, at about 6\,W on GPP and about 45\,W on NGP, where it consists mainly of regulator loss, as in the idle measurement (Section~\ref{sec:power}).

Figure~\ref{fig:fpu_ee} combines throughput and power into energy efficiency.
GPP improves almost linearly with the number of cores and reaches 11.73\,\gflopsw on a full node.
NGP improves faster at low core counts and reaches 14.98\,\gflopsw on a full node, 1.28 times more than GPP.
With a single core, the gap is even larger, at 0.34 against 0.20\,\gflopsw.
NGP is therefore more energy efficient at every core count, even though GPP delivers the higher throughput on a full node.

\subsubsection{Memory Subsystem Performance}
\label{sec:res_mem}
\paragraph{Latency}
\label{sec:res_lmbench}

\begin{figure}[htbp]
    \centering
    \includegraphics[width=\linewidth]{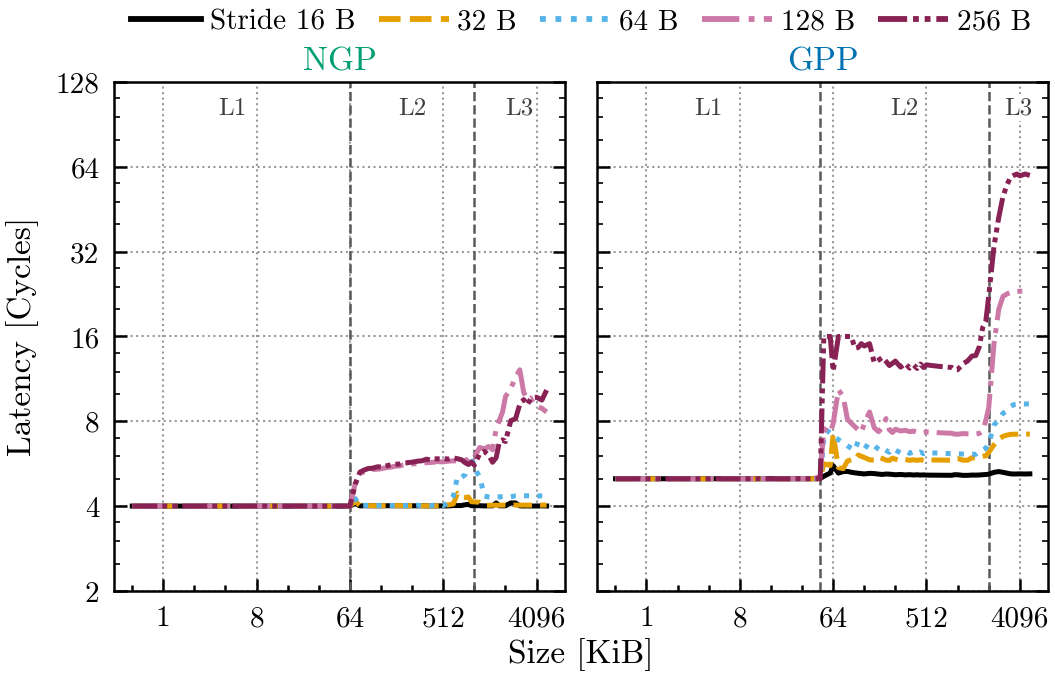}
    \caption{Load latency in cycles measured with \texttt{lat\_mem\_rd} for different strides, at the default frequency. Dashed lines mark the cache borders.}
    \label{fig:lmbench_latency}
\end{figure}

Figure~\ref{fig:lmbench_latency} shows the load latency measured with LMbench in cycles, at the default frequency, for strides from 16 to 256\,B.
Expressing the latency in cycles removes the effect of the different core frequencies.
GPP shows the typical staircase of the cache hierarchy.
Its latency is 5 cycles in L1 and grows with the stride in L2 and L3, up to 61 cycles in L3 with a stride of 256\,B.
GPP also exhibits a higher variability between runs than NGP, with a standard deviation of up to 3.9 cycles.

The latency curves of NGP are much flatter.
With strides of 16 and 32\,B, the latency stays at about 4 cycles across all measured array sizes on NGP and close to its L1 value on GPP.
With a stride of 64\,B, the latency of NGP rises only briefly at the border between L2 and L3 and then drops again.
With strides of 128 and 256\,B, it rises in L2 and around the L2--L3 border, but never exceeds 14 cycles, so that at the largest array size the L3 latency of NGP with a stride of 256\,B is up to 85\% lower than on GPP.
Since \texttt{lat\_mem\_rd} traverses a chain of pointers, such a flat profile indicates that the hardware fetches the data before the load requires it.
A likely cause is the aggressive prefetching of the Neoverse~V2 core, which includes a Sampling Indirect Prefetcher that can follow pointer-based access patterns~\cite{bruce_neoverse_2023}.
On NGP, the measured latency therefore reflects the effectiveness of the prefetcher rather than the raw latency of the caches.

\paragraph{Main-Memory Bandwidth}

\begin{figure}[htbp]
\begin{adjustwidth}{-\extralength}{0cm}
    \centering
    \begin{minipage}[t]{0.49\linewidth}
        \centering
        \includegraphics[width=\linewidth]{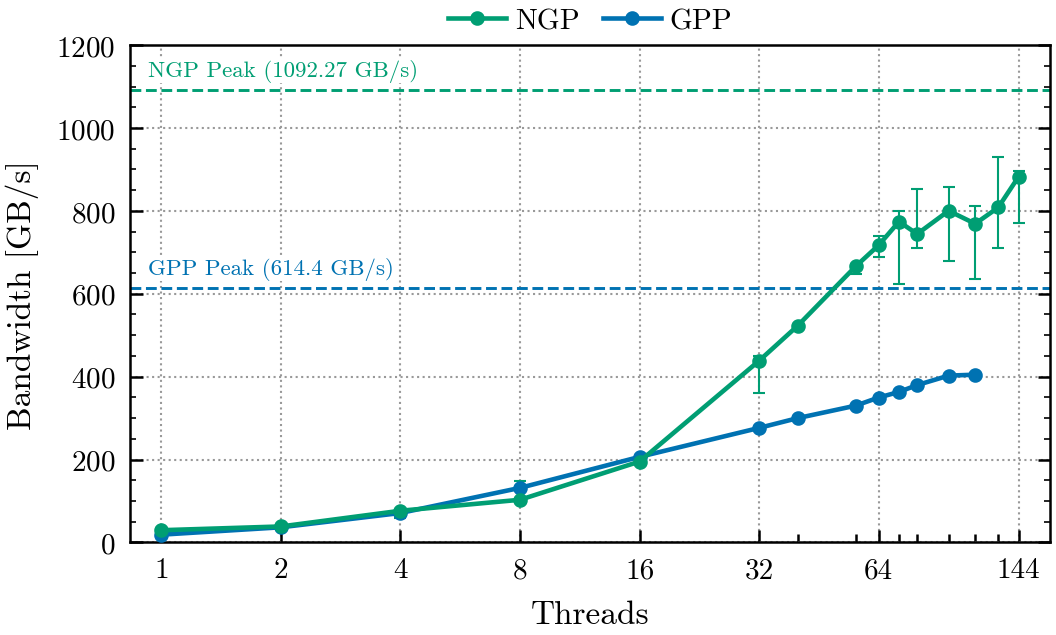}
        \caption{STREAM Triad bandwidth of a full node as a function of the number of threads. Dashed lines mark the theoretical peak of each node.}
        \label{fig:stream_triad}
    \end{minipage}\hfill
    \begin{minipage}[t]{0.49\linewidth}
        \centering
        \includegraphics[width=\linewidth]{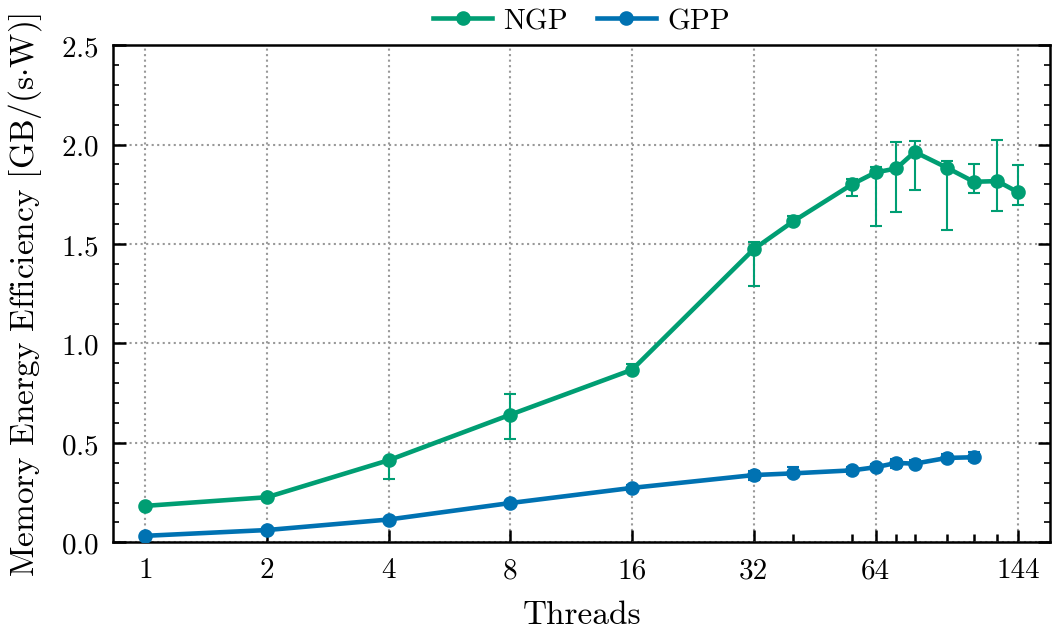}
        \caption{Memory energy efficiency of STREAM Triad as a function of the number of threads.}
        \label{fig:stream_ee}
    \end{minipage}
\end{adjustwidth}
\end{figure}

Figure~\ref{fig:stream_triad} shows the bandwidth of the STREAM Triad kernel as a function of the number of threads, with one thread per core.
The threads are pinned with \texttt{OMP\_PROC\_BIND=spread} and \texttt{OMP\_PLACES=sockets}, which gave the highest bandwidth.
Up to 16 threads, both partitions reach a similar bandwidth.
Beyond that, the curves diverge.
The bandwidth of NGP keeps rising up to a first break at 72 threads, which fill one Grace CPU.
It then fluctuates until the full node reaches 882\,GB/s, about 81\% of its theoretical peak.
From 72 threads on, the NGP results vary strongly between runs, with a standard deviation of up to 98.35\,GB/s.
GPP saturates at 404\,GB/s, 66\% of its theoretical peak.
On a full node, NGP therefore sustains 2.2 times the bandwidth of GPP.

\begin{figure}[htbp]
    \centering
    \includegraphics[width=\linewidth]{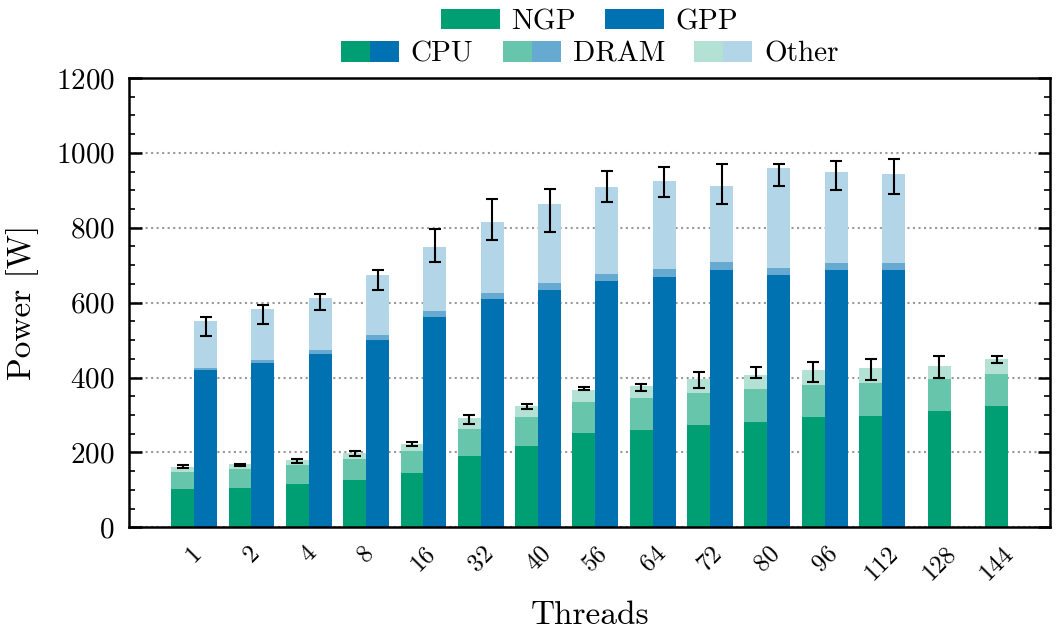}
    \caption{Node power of STREAM Triad as a function of the number of threads, split into CPU, DRAM and the rest of the node.}
    \label{fig:stream_power}
\end{figure}

Figure~\ref{fig:stream_power} shows the corresponding node power.
NGP draws about 162\,W with one thread and at most 450\,W on a full node, about the same as with the FMA kernel.
GPP draws 551\,W with one thread and up to 944\,W on a full node, which is 158 and 206\,W more than with the FMA kernel.
Its CPUs come close to their thermal design power (TDP).
The DRAM of GPP accounts for only 6.5 to 19\,W of this power.
The extra power is already present with one thread.
From there, the power grows with the number of threads at about the same rate as with the FMA kernel.
The higher draw therefore comes from a higher base power of the node when the main memory is in use.
On NGP, no sensor measures the DRAM alone.
NVIDIA provides coefficients to estimate the DRAM power from the memory traffic and states that the regulator loss accounts for 15\% of the TDP power limit~\cite{nvidia_grace_power}.
With this estimate, the DRAM accounts for 3 to 25\,W and the regulator loss for 44 to 62\,W of the NGP node power.
The DRAM part of the NGP bars in Figure~\ref{fig:stream_power}, which EAR derives by subtraction (Section~\ref{sec:power}), therefore consists mainly of regulator loss.

Figure~\ref{fig:stream_ee} combines bandwidth and power into memory energy efficiency.
On both partitions, the efficiency follows the sustained bandwidth.
NGP reaches its highest efficiency, about 2\,GB/(s$\cdot$W), with 80 threads, although the large variation of the bandwidth also affects this value.
GPP is most efficient on a full node, with about 0.43\,GB/(s$\cdot$W).
On a full node, NGP is more than four times as efficient as GPP.

\subsubsection{Network Throughput}
\label{sec:res_net}

\begin{figure}[htbp]
\begin{adjustwidth}{-\extralength}{0cm}
    \centering
    \begin{minipage}[t]{0.49\linewidth}
        \centering
        \includegraphics[width=\linewidth]{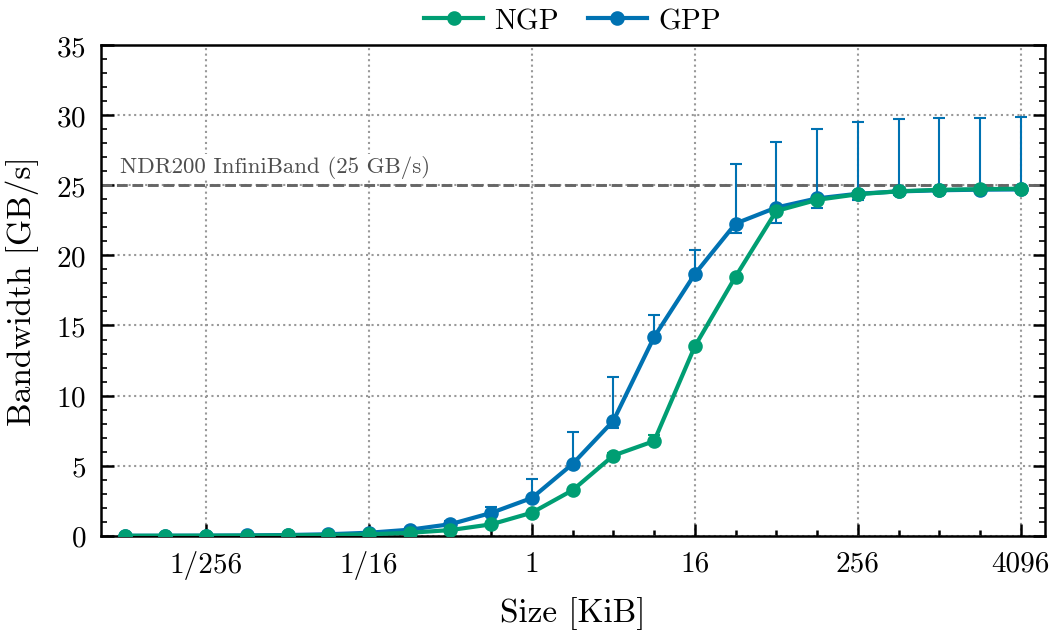}
        \caption{Point-to-point bandwidth between two nodes measured with \texttt{osu\_bw}.}
        \label{fig:osu_bw}
    \end{minipage}\hfill
    \begin{minipage}[t]{0.49\linewidth}
        \centering
        \includegraphics[width=\linewidth]{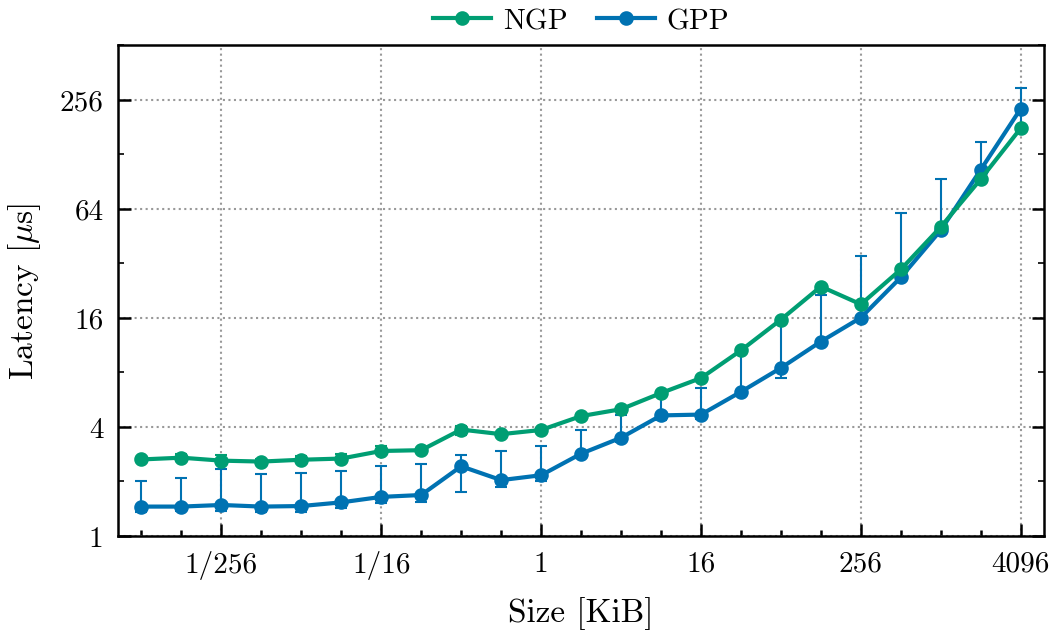}
        \caption{Point-to-point latency between two nodes measured with \texttt{osu\_latency}.}
        \label{fig:osu_lat}
    \end{minipage}
\end{adjustwidth}
\end{figure}

Figures~\ref{fig:osu_bw} and~\ref{fig:osu_lat} show the bandwidth and the latency between a pair of nodes, measured with \texttt{osu\_bw} and \texttt{osu\_latency}.
The expected peak bandwidth is 25\,GB/s, the bandwidth of one NDR200 InfiniBand link.
For small and medium messages, the bandwidth of GPP rises more steeply than that of NGP, for example about 14 against 7\,GB/s at 8\,KiB.
The NGP curve rises more slowly and shows a break around 8\,KiB, where the MPI library changes from the eager to the rendezvous protocol.
The two curves meet at 64\,KiB.
From there on, both partitions saturate close to the link bandwidth.
GPP shows a larger variation between runs.
Three of the five runs reach 24.7\,GB/s, like NGP, while the other two reach 29.8\,GB/s, more than one NDR200 link can carry.
The bandwidth of GPP depends on whether the two nodes are placed in the same tray, rack or island~\cite{banchelli_introducing_2026}.

The latency shows the same trend.
For small messages, NGP has a higher latency than GPP, about 2.6 against 1.5\,$\mu$s.
NGP stays above GPP up to a second break at 128\,KiB, which is also caused by a change of the communication protocol.
For larger messages, the two partitions show a similar latency again.

\begin{figure}[htbp]
\begin{adjustwidth}{-\extralength}{0cm}
    \centering
    \begin{minipage}[t]{0.49\linewidth}
        \centering
        \includegraphics[width=\linewidth]{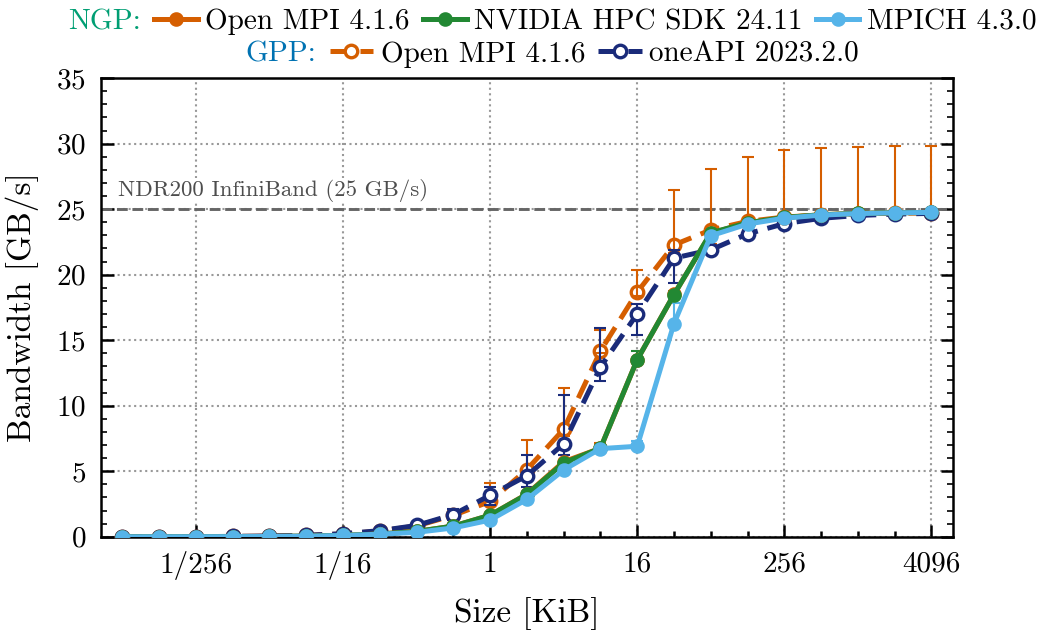}
        \caption{Point-to-point bandwidth between two nodes for different MPI implementations.}
        \label{fig:osu_bw_mpi}
    \end{minipage}\hfill
    \begin{minipage}[t]{0.49\linewidth}
        \centering
        \includegraphics[width=\linewidth]{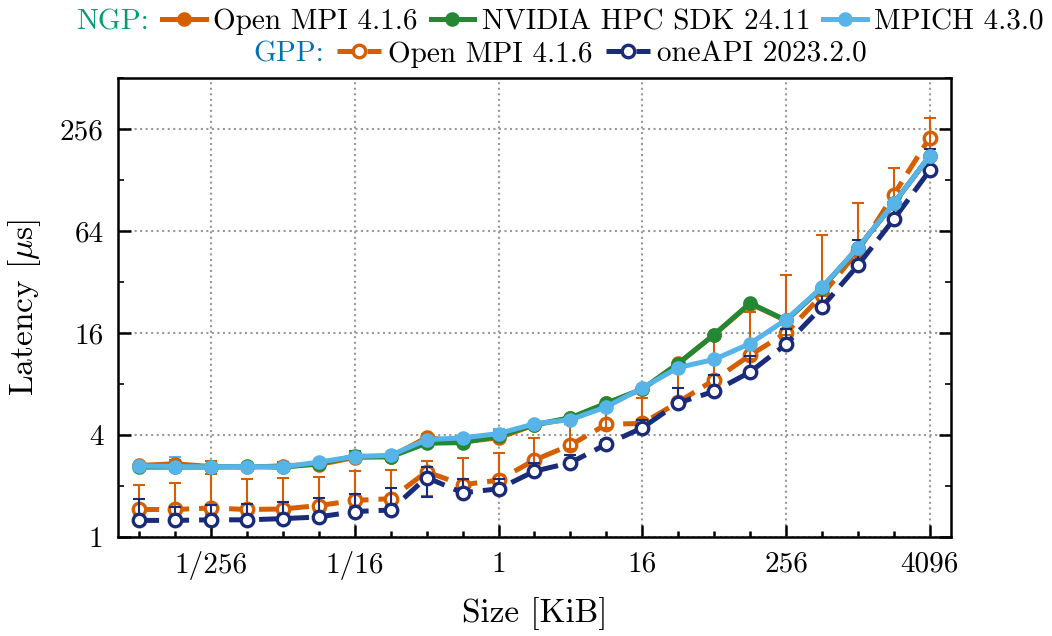}
        \caption{Point-to-point latency between two nodes for different MPI implementations.}
        \label{fig:osu_lat_mpi}
    \end{minipage}
\end{adjustwidth}
\end{figure}

Figures~\ref{fig:osu_bw_mpi} and~\ref{fig:osu_lat_mpi} compare the MPI implementations of each partition.
On NGP, Open MPI and the MPI library of the NVIDIA HPC SDK give almost identical results.
MPICH stays at about 7\,GB/s from 8 to 16\,KiB, where the other implementations already reach 13.5\,GB/s, but it has the lowest latency from 64 to 128\,KiB, since it does not show the second break.
On GPP, Intel MPI has a lower latency than Open MPI at every message size, for example 1.26 against 1.45\,$\mu$s for small messages.
For large messages, all implementations reach about 24.7\,GB/s.

\begin{figure}[htbp]
\begin{adjustwidth}{-\extralength}{0cm}
    \centering
    \includegraphics[width=\linewidth]{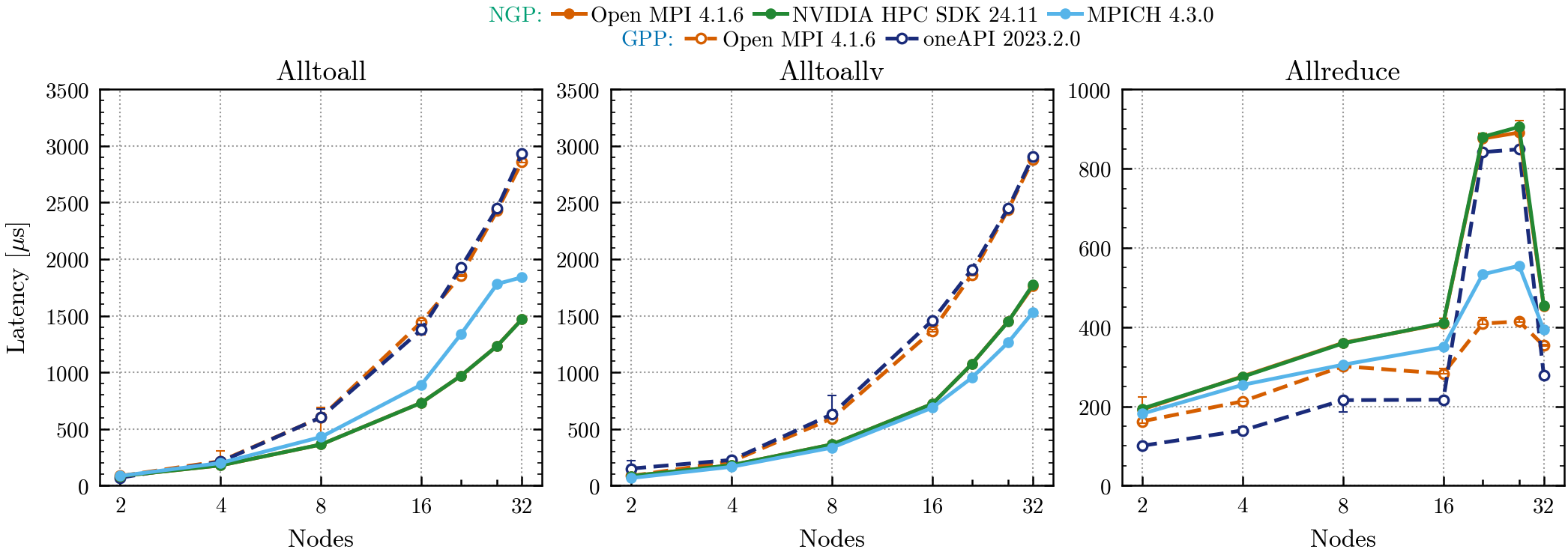}
    \caption{Latency of \texttt{MPI\_Alltoall}, \texttt{MPI\_Alltoallv} and \texttt{MPI\_Allreduce} with messages of 1\,MiB as a function of the number of nodes, for different MPI implementations.}
    \label{fig:osu_coll}
\end{adjustwidth}
\end{figure}

Figure~\ref{fig:osu_coll} shows the latency of \texttt{MPI\_Alltoall}, \texttt{MPI\_Alltoallv} and \texttt{MPI\_Allreduce} with messages of 1\,MiB on 2 to 32 nodes with one MPI process per node, for the five combinations of partition and MPI implementation.
Smaller message sizes show similar trends, which become more pronounced as the message size grows.
The latency differs significantly between the MPI implementations and between the partitions.
For \texttt{MPI\_Alltoall} and \texttt{MPI\_Alltoallv}, GPP is slower than NGP with both of its MPI implementations.
On 32 nodes, \texttt{MPI\_Alltoall} takes about 2,900\,$\mu$s on GPP, against 1,470 to 1,850\,$\mu$s on NGP.
On NGP, MPICH is the slowest implementation for \texttt{MPI\_Alltoall} but the fastest for \texttt{MPI\_Alltoallv}.
\texttt{MPI\_Allreduce} behaves very differently, probably because each implementation selects a different algorithm for this operation.
The NVIDIA HPC SDK is the slowest, followed by Open MPI on NGP and Intel MPI on GPP, then by MPICH, while Open MPI on GPP is the fastest.
On 21 and 27 nodes, the latency rises suddenly and drops again on 32 nodes, because these node counts are not powers of two.

\subsubsection{Frequency Impact}
\label{sec:res_freq}

The CPU frequency can be set between 100\,MHz and 3.42\,GHz on NGP and between 800\,MHz and 3.8\,GHz on GPP.
In the following figures, the labels next to each point give the sustained frequency measured during the run.

\paragraph{Floating-Point Throughput}
\label{sec:res_freq_fpu}

\begin{figure}[htbp]
\begin{adjustwidth}{-\extralength}{0cm}
    \centering
    \begin{minipage}[t]{0.49\linewidth}
        \centering
        \includegraphics[width=\linewidth]{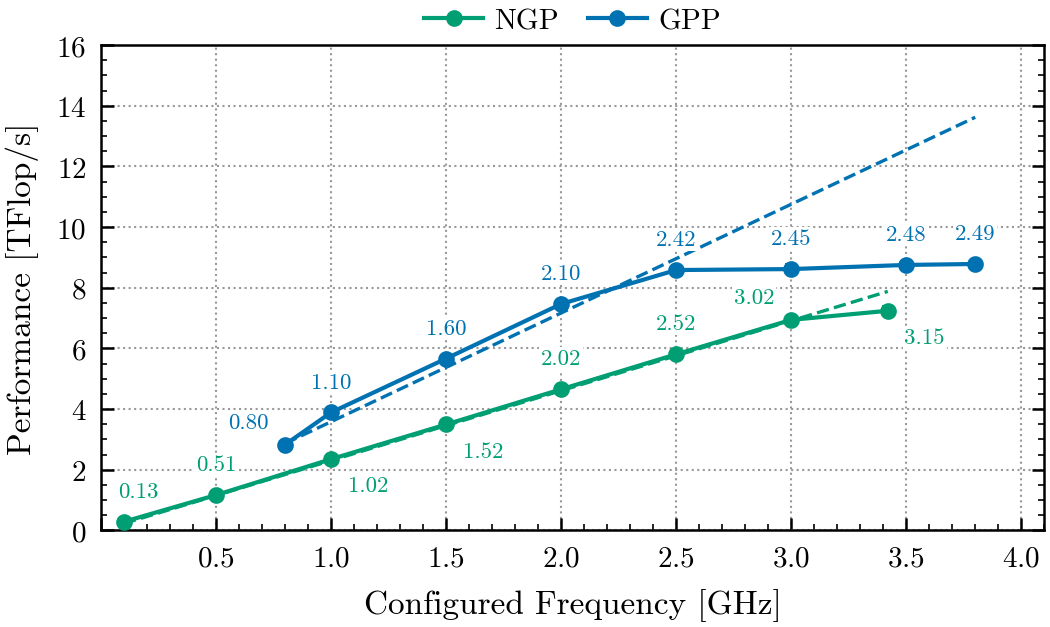}
        \caption{Throughput of the FMA kernel (SVE on NGP, AVX-512 on GPP, double precision) on a full node as a function of the configured frequency. Labels give the sustained frequency in GHz; dashed lines show linear scaling.}
        \label{fig:freq_fpu}
    \end{minipage}\hfill
    \begin{minipage}[t]{0.49\linewidth}
        \centering
        \includegraphics[width=\linewidth]{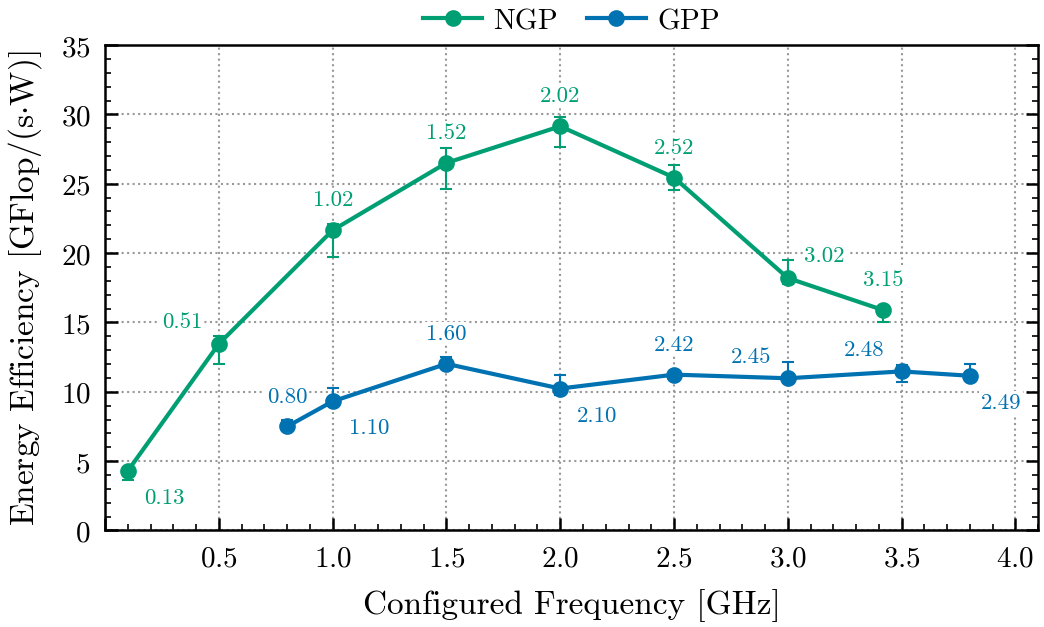}
        \caption{Energy efficiency of the FMA kernel on a full node as a function of the configured frequency.}
        \label{fig:freq_fpu_ee}
    \end{minipage}
\end{adjustwidth}
\end{figure}

Figure~\ref{fig:freq_fpu} shows the throughput of the FMA kernel on a full node.
On NGP, the throughput grows almost linearly with the frequency.
The sustained frequency follows the configured value up to 3.0\,GHz.
At the highest setting of 3.42\,GHz, the cores sustain 3.15\,GHz.
GPP is faster at every configured frequency, but stops scaling above 2.5\,GHz, where the sustained frequency stays between 2.42 and 2.49\,GHz.
This ceiling is likely the all-core turbo limit for AVX-512, since runs with scalar or AVX2 instructions do not show it.

The energy efficiency of the two partitions responds very differently to the frequency (Figure~\ref{fig:freq_fpu_ee}).
On GPP, it rises from 7.50\,\gflopsw at 800\,MHz to a maximum of 12.02\,\gflopsw at 1.5\,GHz and then stays mostly constant, between 10.23 and 12.02\,\gflopsw, up to 3.8\,GHz.
On NGP, it follows a clear curve with a maximum of 29.14\,\gflopsw at 2.0\,GHz, almost twice the value at the highest setting, with diminishing returns above.
At 100\,MHz, the efficiency of NGP drops to 4.31\,\gflopsw, below the lowest value of GPP.
Apart from these lowest settings, NGP is more energy efficient than GPP at every frequency, even though GPP delivers the higher throughput.

\paragraph{Main-Memory Bandwidth}
\label{sec:res_freq_stream}

\begin{figure}[htbp]
\begin{adjustwidth}{-\extralength}{0cm}
    \centering
    \begin{minipage}[t]{0.49\linewidth}
        \centering
        \includegraphics[width=\linewidth]{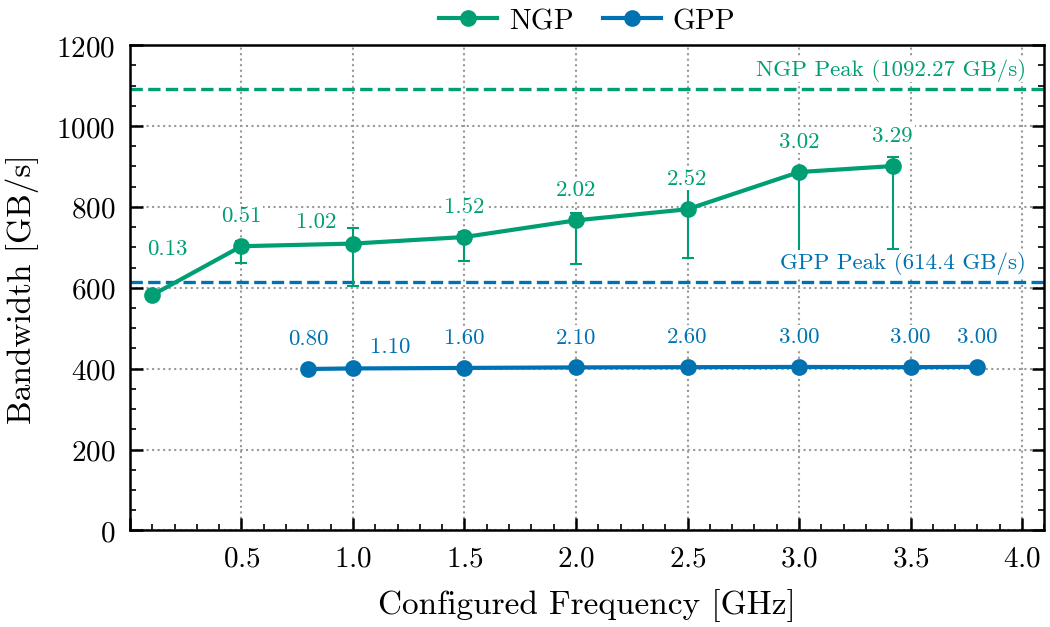}
        \caption{STREAM Triad bandwidth of a full node as a function of the configured frequency.}
        \label{fig:freq_stream}
    \end{minipage}\hfill
    \begin{minipage}[t]{0.49\linewidth}
        \centering
        \includegraphics[width=\linewidth]{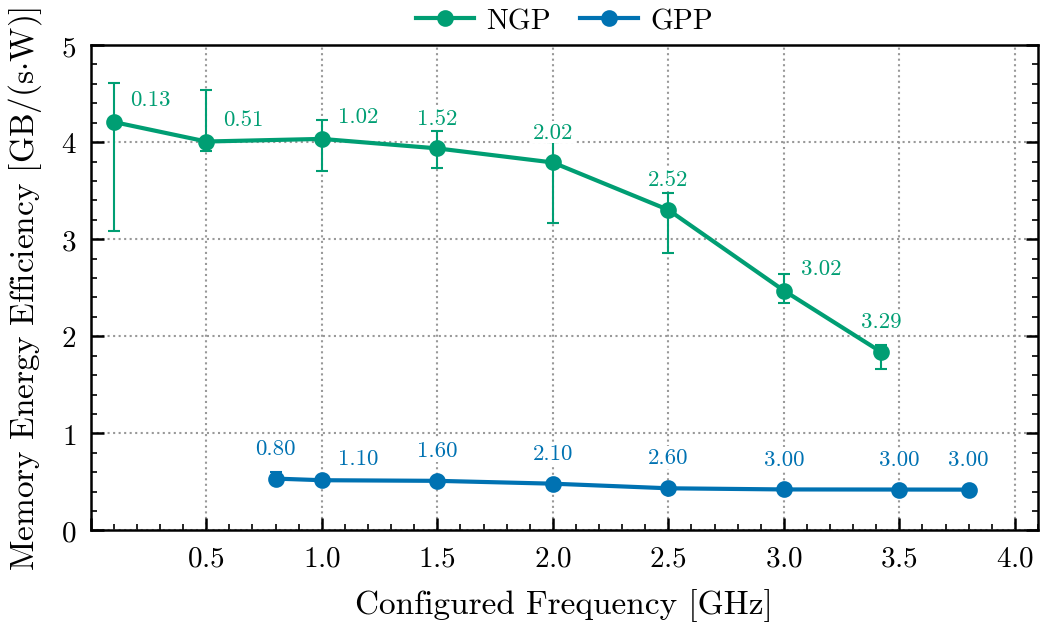}
        \caption{Memory energy efficiency of STREAM Triad on a full node as a function of the configured frequency.}
        \label{fig:freq_stream_ee}
    \end{minipage}
\end{adjustwidth}
\end{figure}

Figure~\ref{fig:freq_stream} shows the STREAM Triad bandwidth of a full node for different configured frequencies.
On GPP, the bandwidth does not change with the core frequency and stays at about 400\,GB/s.
This behavior is expected, since the memory bandwidth of Sapphire Rapids depends on the uncore frequency, which drives the mesh and the memory controllers and is managed independently of the core frequency~\cite{corbalan_explicit_2021}.
At the same time, the sustained core frequency of GPP does not exceed 3.0\,GHz in this test, as STREAM brings the node close to its power limit.
On NGP, in contrast, the bandwidth depends on the core frequency.
It already reaches 581.9\,GB/s at 100\,MHz, which is 53\% of the theoretical peak and more than GPP reaches at any frequency.
It then increases slowly but steadily up to about 900\,GB/s at the highest setting.
At this setting, the cores sustain 3.29\,GHz, which is higher than the 3.15\,GHz of the FMA kernel and thus supports the conclusion that the frequency of NGP is limited by the power drawn under load.

Because NGP reaches a high bandwidth already at low frequencies, its memory energy efficiency is highest at the lowest settings, with about 4\,GB/(s$\cdot$W) (Figure~\ref{fig:freq_stream_ee}).
At higher frequencies, the power grows faster than the bandwidth, from 126\,W at the lowest to 450\,W at the highest setting.
The efficiency therefore decreases, most steeply at the highest settings, down to 1.85\,GB/(s$\cdot$W).
On GPP, the power increases from 747 to 960\,W while the bandwidth stays constant, so that its efficiency decreases only slightly, from about 0.53 to 0.43\,GB/(s$\cdot$W).
For memory-bound codes, lowering the core frequency is therefore an effective way to save energy on NGP, where a moderate loss of bandwidth comes with a more than twofold gain in efficiency, but has little effect on GPP.

\subsection{Scientific Applications}
\label{sec:res_apps}
\subsubsection{Alya}
\label{sec:res_alya}

\begin{figure}[htbp]
\begin{adjustwidth}{-\extralength}{0cm}
    \centering
    \begin{minipage}[t]{0.49\linewidth}
        \centering
        \includegraphics[width=\linewidth]{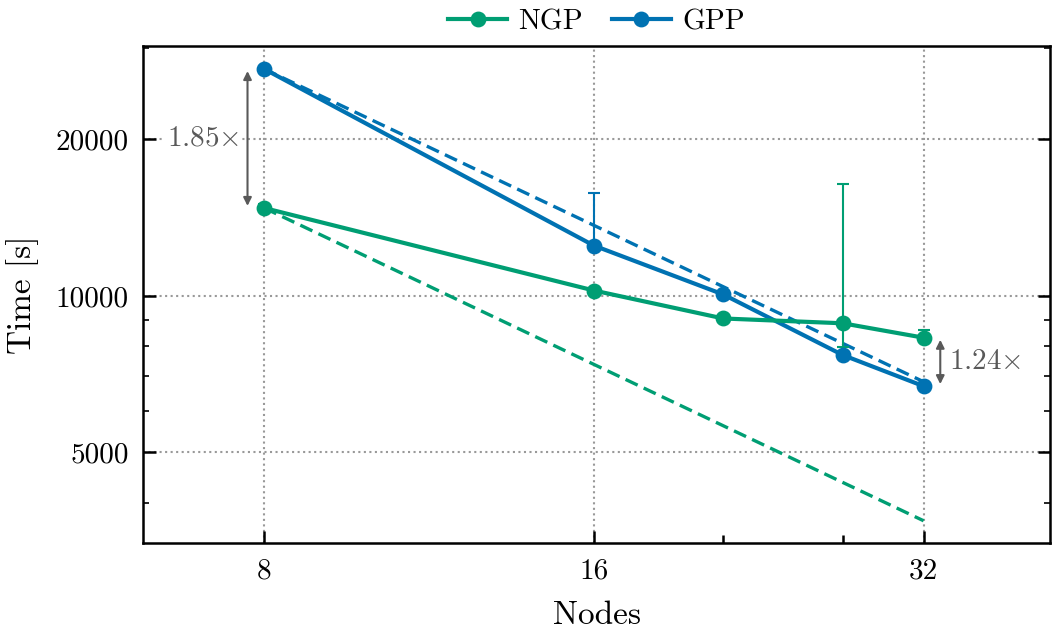}
        \caption{Execution time of Alya as a function of the number of nodes. Dashed lines show ideal scaling. Both axes are logarithmic.}
        \label{fig:alya_time}
    \end{minipage}\hfill
    \begin{minipage}[t]{0.49\linewidth}
        \centering
        \includegraphics[width=\linewidth]{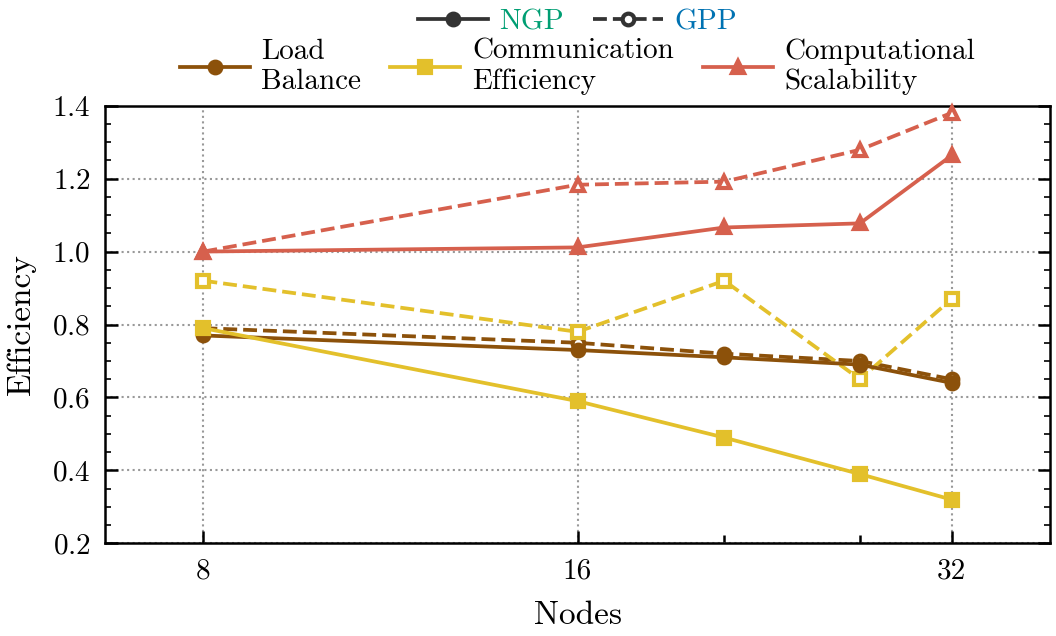}
        \caption{Efficiency metrics of Alya as a function of the number of nodes. Solid lines show NGP, dashed lines GPP. The y-axis starts at 0.2.}
        \label{fig:alya_eff}
    \end{minipage}
\end{adjustwidth}
\end{figure}

Figure~\ref{fig:alya_time} shows the execution time of Alya when increasing the number of nodes from 8 to 32, with the dashed lines representing the ideal scalability of each partition with respect to its baseline run on 8 nodes.

In the baseline run, NGP completes the simulation 1.85 times faster than GPP.
This advantage stems from the memory-bound nature of Alya, which benefits from the higher memory bandwidth of Grace, as a full NGP node sustains 2.2 times the STREAM bandwidth of a GPP node (Section~\ref{sec:res_mem}).
Beyond 8 nodes, however, the two partitions scale very differently.
While GPP scales slightly superlinearly, with a parallel efficiency of 102 to 109\% relative to 8 nodes and a speedup of 4.08 on 32 nodes, NGP deviates early from its ideal line and reaches a speedup of only 1.78.
Thus, the initial advantage of NGP turns into a 1.24 times longer execution time on 32 nodes.

This comparison at equal node count still favors NGP, since an NGP node provides 144 cores against 112 on GPP.
To also compare both partitions at equal core count, we run all applications on 21 NGP nodes and 27 GPP nodes, which both provide 3,024 cores.
Even at this core count, NGP remains 1.18 times slower than GPP, which confirms the trend observed with the same node count.
In addition, the NGP runs show some variation at higher node counts, which is largest on 27 nodes with a standard deviation of 4,625\,s.

The efficiency metrics in Figure~\ref{fig:alya_eff} explain this difference in scalability.
\emph{Load Balance} and \emph{Computational Scalability} behave similarly on both partitions, with the \emph{Computational Scalability} above 1 on both.
The gap between the partitions instead originates from the \emph{Communication Efficiency}.
On NGP, the \emph{Communication Efficiency} drops from 0.79 on 8 nodes to 0.32 on 32 nodes, while on GPP it is 0.92 on 8 nodes and still 0.87 on 32 nodes.
This matches the network results of Section~\ref{sec:res_net}, where NGP shows a higher latency for small messages and a lower bandwidth for medium-sized messages than GPP.

\begin{figure}[htbp]
    \centering
    \includegraphics[width=\linewidth]{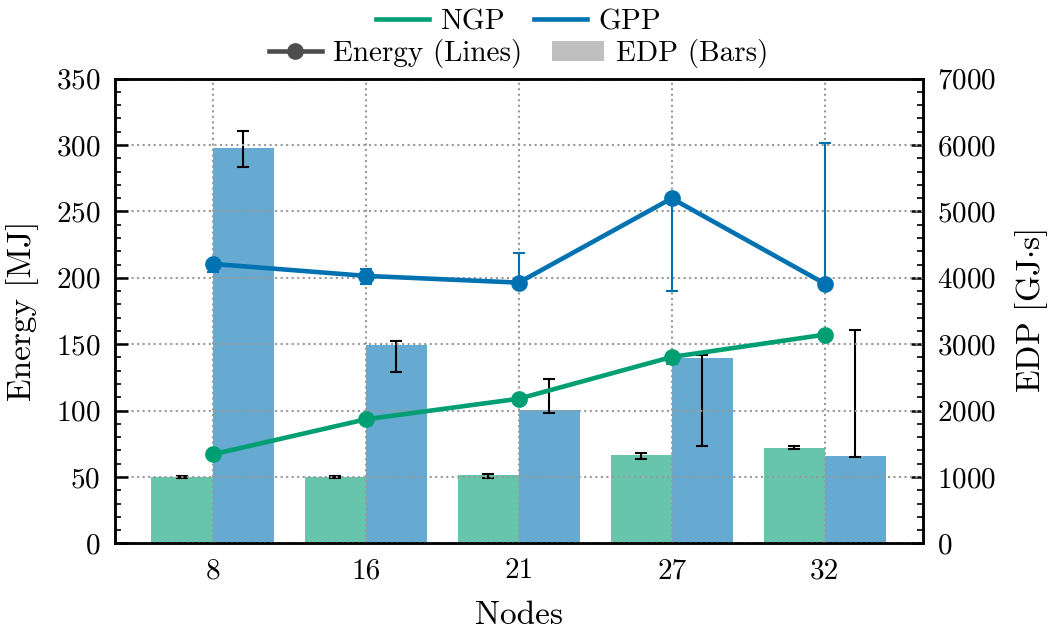}
    \caption{Energy to solution (lines, left axis) and EDP (bars, right axis) of Alya as a function of the number of nodes.}
    \label{fig:alya_energy}
\end{figure}

In terms of energy, the node power of both partitions remains almost constant across node counts (Figure~\ref{fig:alya_energy}).
NGP draws between 536 and 562\,W, with a slight decrease of 25\,W from 8 to 32 nodes, while GPP draws between 875 and 918\,W.
This power level of GPP lies well above the at most 800\,W of the compute-bound FMA kernel and close to the 944\,W of STREAM, which again reflects the memory-bound behavior of Alya.
Since the power hardly changes, the energy to solution is determined mainly by the scaling behavior of each partition.
Owing to its near-ideal scaling, GPP keeps its energy to solution almost constant, whereas the limited scalability of NGP leads to an energy to solution that increases with the number of nodes.
Nevertheless, NGP requires less energy than GPP at every node count.
The only exception to this trend is an outlier of GPP on 27 nodes, visible in both energy and EDP.
On this node count, the \emph{Communication Efficiency} of the GPP runs varies between 0.59 and 0.90, which indicates that this outlier also originates from communication.
The EDP of NGP is also lower up to 27 nodes, while on 32 nodes GPP reaches the lower value, 1,309 against 1,436\,GJ$\cdot$s.

\subsubsection{GROMACS}
\label{sec:res_gromacs}

\begin{figure}[htbp]
\begin{adjustwidth}{-\extralength}{0cm}
    \centering
    \begin{minipage}[t]{0.49\linewidth}
        \centering
        \includegraphics[width=\linewidth]{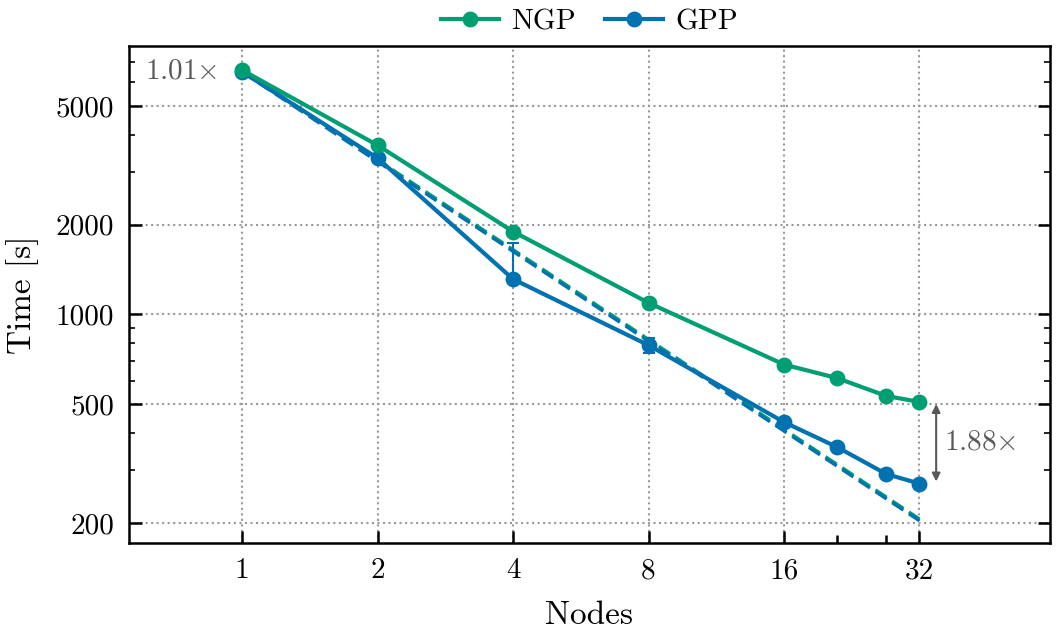}
        \caption{Execution time of GROMACS as a function of the number of nodes. Dashed lines show ideal scaling with respect to the single-node run. Both axes are logarithmic.}
        \label{fig:gromacs_time}
    \end{minipage}\hfill
    \begin{minipage}[t]{0.49\linewidth}
        \centering
        \includegraphics[width=\linewidth]{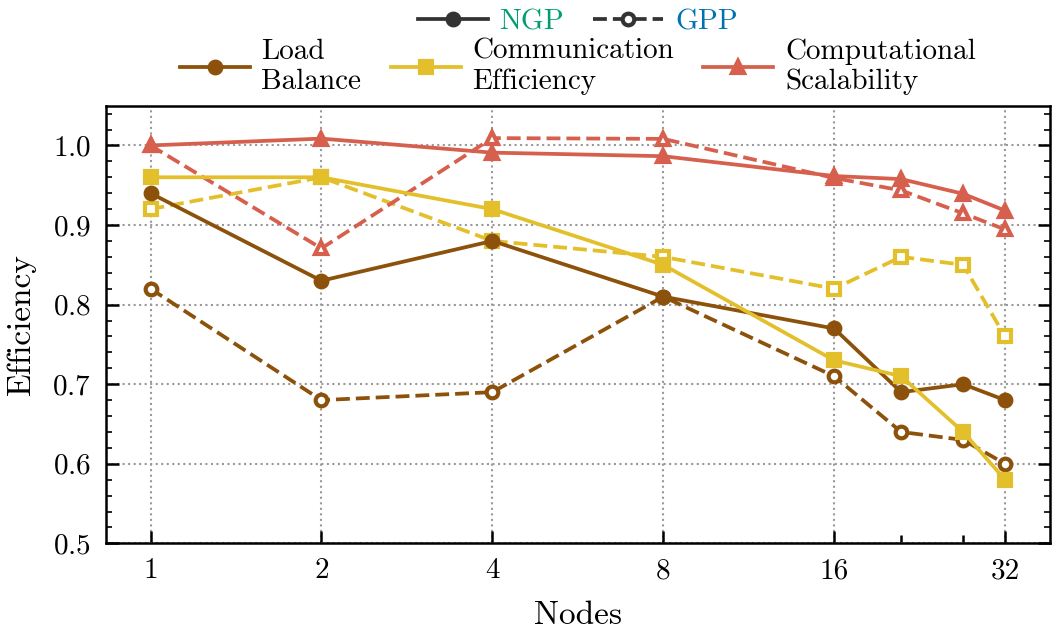}
        \caption{Efficiency metrics of GROMACS as a function of the number of nodes. Solid lines show NGP, dashed lines GPP. The y-axis starts at 0.5.}
        \label{fig:gromacs_eff}
    \end{minipage}
\end{adjustwidth}
\end{figure}

The strong scaling of GROMACS from 1 to 32 nodes is presented in Figure~\ref{fig:gromacs_time}.
In contrast to Alya, GROMACS runs in a similar time on both partitions on a single node.
This behavior is likely related to the compute-bound nature of the code at low node counts, where the higher memory bandwidth of NGP plays only a minor role.
From 4 nodes on, however, the two partitions diverge clearly.
GPP scales near-ideally up to 16 nodes (even superlinearly on 4 and 8 nodes) and reaches a speedup of 24.02 on 32 nodes, which corresponds to a scaling efficiency of 75\%.
NGP, in contrast, reaches a speedup of only 12.95, which corresponds to a scaling efficiency of 41\%.
As a result, GPP is 1.88 times faster than NGP on 32 nodes.
At equal core count, on 21 NGP nodes and 27 GPP nodes, the gap even grows to 2.10 times.
The largest run-to-run variation occurs on 4 GPP nodes, with a standard deviation of about 245\,s, or 17\% of the mean.
The efficiency metrics in Figure~\ref{fig:gromacs_eff} show a gradual decrease of both the \emph{Load Balance} and the \emph{Communication Efficiency} with the number of nodes on both partitions.
The \emph{Load Balance} of NGP stays equal to or above that of GPP at every node count, so the lower scalability of NGP originates from the \emph{Communication Efficiency}, which from 16 nodes on is 0.09 to 0.21 lower than on GPP.
GPP, in turn, shows markedly lower values for the \emph{Load Balance} on 2 and 4 nodes and for the \emph{Computational Scalability} on 2 nodes, which reflects the variability of these runs rather than a systematic trend.

\begin{figure}[htbp]
    \centering
    \includegraphics[width=\linewidth]{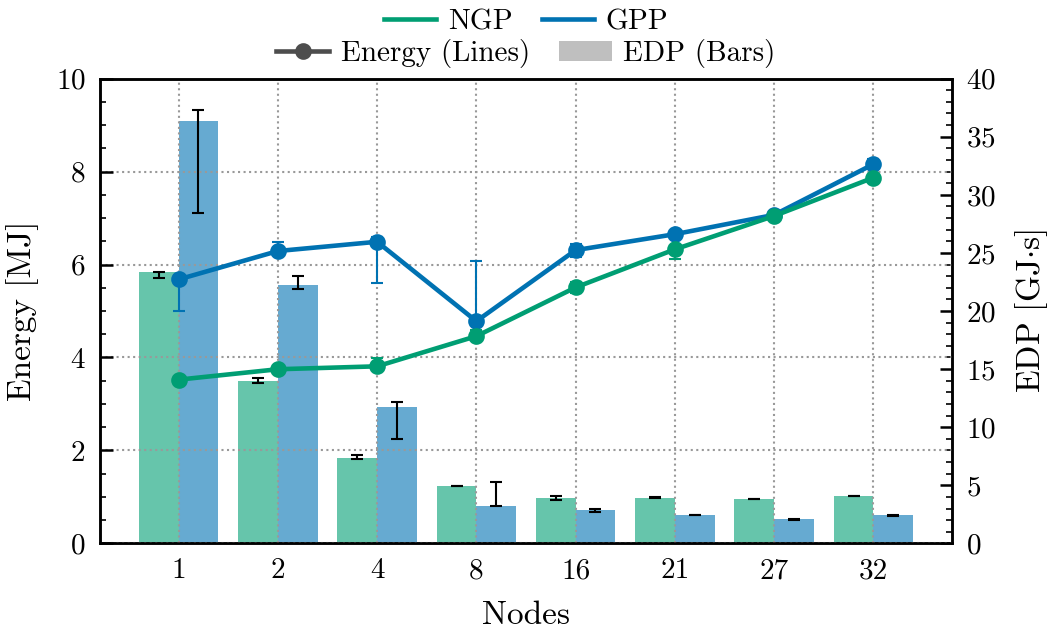}
    \caption{Energy to solution (lines, left axis) and EDP (bars, right axis) of GROMACS as a function of the number of nodes.}
    \label{fig:gromacs_energy}
\end{figure}

In terms of power, NGP draws slightly less as the number of nodes increases, whereas GPP remains almost constant (Figure~\ref{fig:gromacs_energy}).
On NGP, the node power decreases from 532\,W on one node to 474\,W on 32 nodes, while GPP draws between 864 and 902\,W across all node counts.
The decrease on NGP likely follows from its decreasing \emph{Load Balance}, since cores that wait for others draw less power, an effect that also appears for Quantum ESPRESSO (Section~\ref{sec:res_qe}).
Owing to its lower power, NGP requires less energy than GPP at every node count, although the gap shrinks with its declining scaling efficiency and almost vanishes on 27 nodes.
The energy of GPP additionally shows a local minimum on 8 nodes, where it drops to 4.78\,MJ before rising again with the node count, which may be related to the superlinear scaling of GPP on 4 and 8 nodes.
Regarding the EDP, the better scaling of GPP pays off from 8 nodes on.
On 8 nodes, GPP already reaches 3.26 against 4.93\,GJ$\cdot$s on NGP.
From 16 nodes on, it stays between 2.1 and 2.8\,GJ$\cdot$s, with its minimum on 27 nodes, whereas the EDP of NGP does not fall below 3.8\,GJ$\cdot$s, which it reaches on 21 and 27 nodes.
GPP therefore offers the better trade-off between energy and time from 8 nodes on.
Finally, the EDP varies considerably between runs, with a standard deviation of up to 4.84\,GJ$\cdot$s.
Since the node power varies much less, this variability originates from the execution time rather than from the power draw.

\subsubsection{OpenFOAM}
\label{sec:res_openfoam}

\begin{figure}[htbp]
\begin{adjustwidth}{-\extralength}{0cm}
    \centering
    \begin{minipage}[t]{0.49\linewidth}
        \centering
        \includegraphics[width=\linewidth]{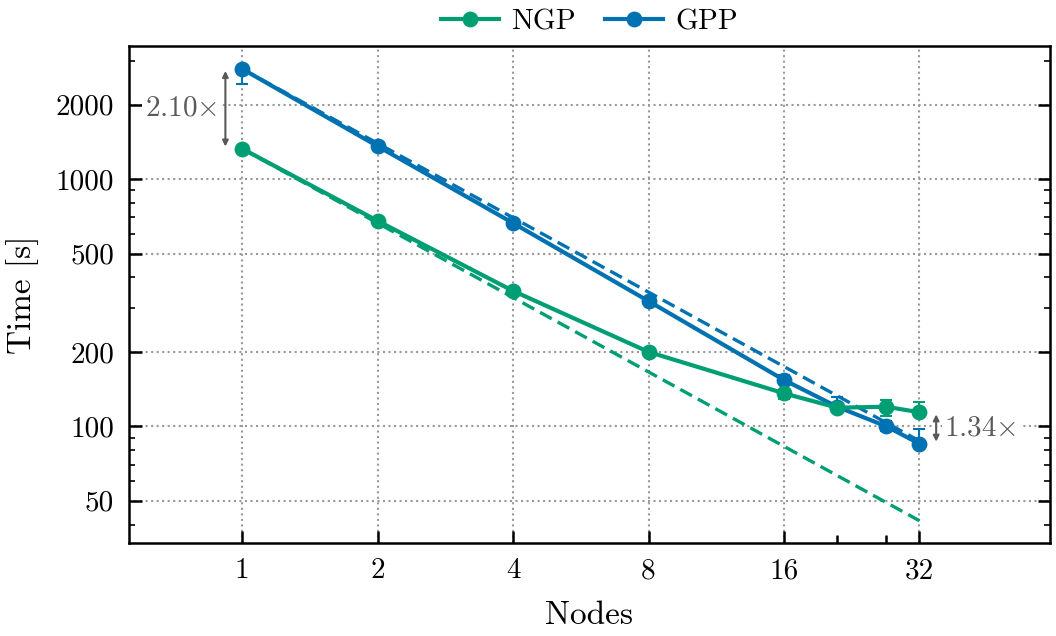}
        \caption{Execution time of OpenFOAM as a function of the number of nodes. Dashed lines show ideal scaling with respect to the single-node run. Both axes are logarithmic.}
        \label{fig:openfoam_time}
    \end{minipage}\hfill
    \begin{minipage}[t]{0.49\linewidth}
        \centering
        \includegraphics[width=\linewidth]{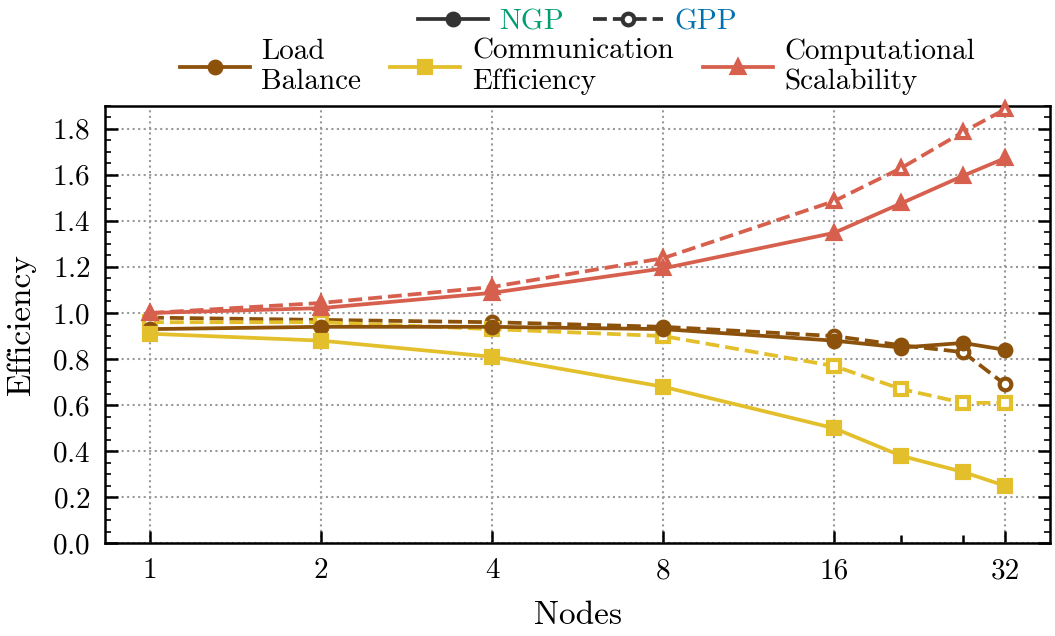}
        \caption{Efficiency metrics of OpenFOAM as a function of the number of nodes. Solid lines show NGP, dashed lines GPP.}
        \label{fig:openfoam_eff}
    \end{minipage}
\end{adjustwidth}
\end{figure}

For OpenFOAM, Figure~\ref{fig:openfoam_time} presents the execution time of a production run on 1 to 32 nodes.
On a single node, NGP completes the simulation 2.10 times faster than GPP, the largest advantage among the four applications.
As for Alya, this advantage reflects the memory-bound nature of the code, which benefits from the higher memory bandwidth of Grace.
With an increasing number of nodes, however, the two partitions again scale very differently.
GPP follows its ideal line over the whole range and even scales slightly superlinearly, reaching a speedup of 32.84 on 32 nodes, whereas NGP reaches a speedup of only 11.6.
Consequently, both partitions need almost the same time on 21 nodes.
On 32 nodes, GPP is 1.34 times faster than NGP.

The efficiency metrics in Figure~\ref{fig:openfoam_eff} attribute this loss of scalability mainly to communication.
On NGP, the \emph{Communication Efficiency} drops from 0.91 on a single node to 0.25 on 32 nodes, whereas on GPP it only decreases to 0.61.
In addition, the \emph{Computational Scalability} rises above 1 on both partitions but grows more strongly on GPP, which explains its superlinear scaling.
As for Alya, the stronger decline of the \emph{Communication Efficiency} on NGP is consistent with its higher latency and lower bandwidth for small and medium-sized messages (Section~\ref{sec:res_net}).

\begin{figure}[htbp]
    \centering
    \includegraphics[width=\linewidth]{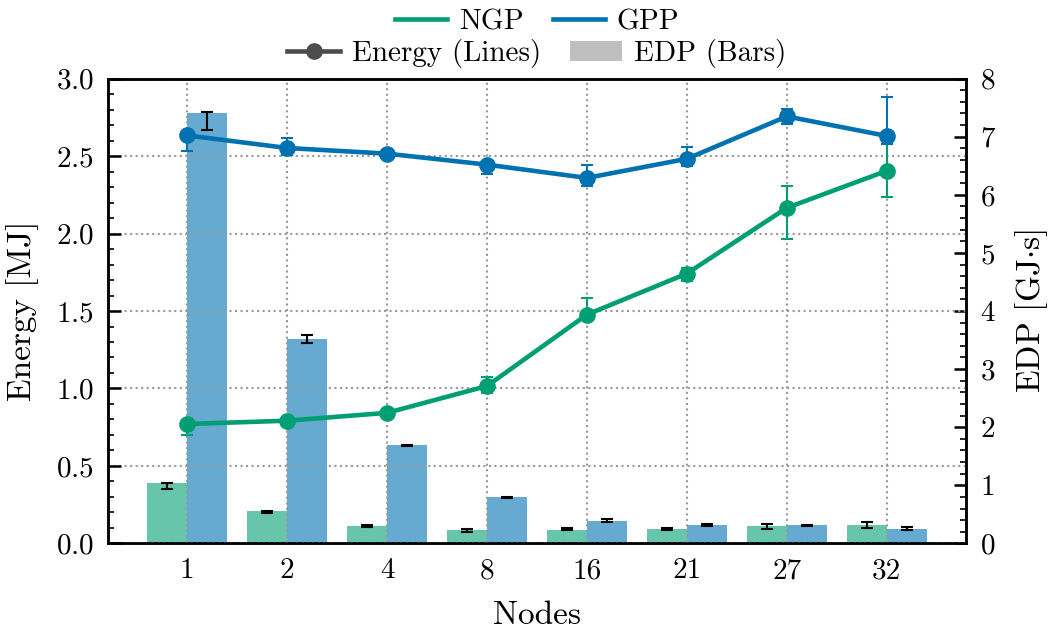}
    \caption{Energy to solution (lines, left axis) and EDP (bars, right axis) of OpenFOAM as a function of the number of nodes.}
    \label{fig:openfoam_energy}
\end{figure}

In terms of energy, the node power of both partitions stays almost constant across node counts, at about 570\,W on NGP and 930\,W on GPP (Figure~\ref{fig:openfoam_energy}).
On GPP, this level is close to the 944\,W of STREAM, which again matches the memory-bound behavior of OpenFOAM.
With a constant power, the energy to solution directly follows the scaling behavior.
The near-ideal scaling of GPP keeps its energy to solution almost constant, whereas on NGP the execution time does not decrease in proportion to the number of nodes, so that its energy grows with the node count.
Nevertheless, NGP requires less energy than GPP at every node count, although the gap almost closes on 32 nodes.
The EDP shows the same development.
On a single node, NGP achieves an about seven times lower EDP than GPP, owing to both its shorter execution time and its lower power, but this advantage shrinks with its poorer scaling, until GPP reaches the lower EDP on 32 nodes, 0.24 against 0.32\,GJ$\cdot$s.

\subsubsection{Quantum ESPRESSO}
\label{sec:res_qe}

\begin{figure}[htbp]
\begin{adjustwidth}{-\extralength}{0cm}
    \centering
    \begin{minipage}[t]{0.49\linewidth}
        \centering
        \includegraphics[width=\linewidth]{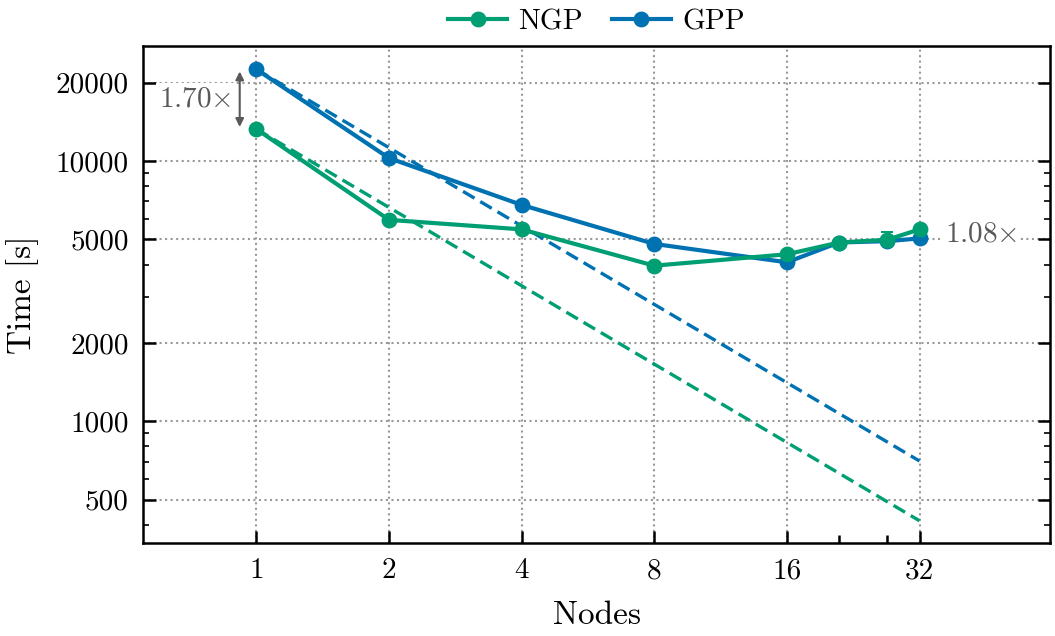}
        \caption{Execution time of Quantum ESPRESSO as a function of the number of nodes. Dashed lines show ideal scaling with respect to the single-node run. Both axes are logarithmic.}
        \label{fig:qe_time}
    \end{minipage}\hfill
    \begin{minipage}[t]{0.49\linewidth}
        \centering
        \includegraphics[width=\linewidth]{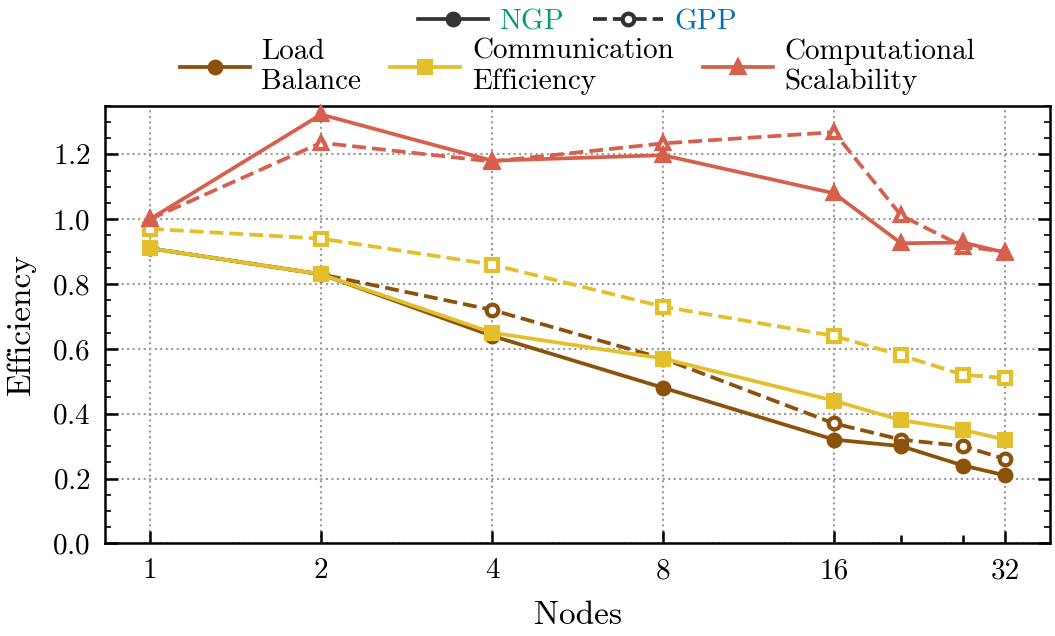}
        \caption{Efficiency metrics of Quantum ESPRESSO as a function of the number of nodes. Solid lines show NGP, dashed lines GPP.}
        \label{fig:qe_eff}
    \end{minipage}
\end{adjustwidth}
\end{figure}

Quantum ESPRESSO shows the weakest scalability of the four applications on both partitions (Figure~\ref{fig:qe_time}).
On a single node, NGP is 1.70 times faster than GPP, similar to Alya and OpenFOAM.
Beyond a few nodes, however, the execution time hardly decreases on either partition.
NGP reaches its shortest time on 8 nodes and GPP on 16 nodes, after which both become slower again.
On 32 nodes, the speedup amounts to only 2.42 on NGP and 4.46 on GPP, so that the two partitions end up almost equal, with GPP 1.08 times faster.

The efficiency metrics in Figure~\ref{fig:qe_eff} reveal that, unlike for the other applications, the \emph{Load Balance} is the main limitation on both partitions, as it drops to about 0.2 on 32 nodes.
The \emph{Communication Efficiency} decreases as well and, as for the other applications, more strongly on NGP than on GPP, which points to the network as an additional bottleneck on NGP.
The \emph{Computational Scalability} is not ideal either and varies strongly with the number of nodes.

\begin{figure}[htbp]
    \centering
    \includegraphics[width=\linewidth]{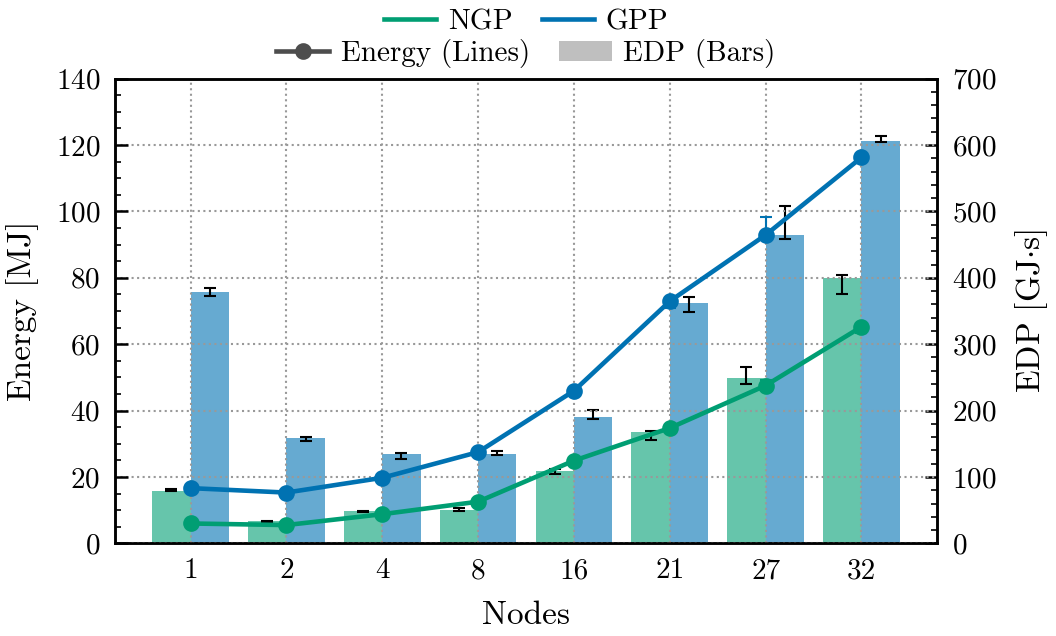}
    \caption{Energy to solution (lines, left axis) and EDP (bars, right axis) of Quantum ESPRESSO as a function of the number of nodes.}
    \label{fig:qe_energy}
\end{figure}

The load imbalance also shapes the power draw (Figure~\ref{fig:qe_energy}).
While the node power of GPP stays between 688 and 740\,W, that of NGP drops from 455\,W on one node to 333\,W on 32 nodes, since cores that wait for others do less work and therefore draw less power.
As in GROMACS, this effect is more pronounced on NGP.
Because the execution time decreases only little with more nodes, the energy to solution increases with the node count on both partitions.
NGP nevertheless requires less energy and achieves a lower EDP than GPP at every node count.
The lowest EDP is reached on 2 nodes on NGP and on 4 nodes on GPP, which marks the most efficient configuration of this code on each partition.

\subsubsection{Compiler Discussion}
\label{sec:res_compiler}

\begin{figure}[htbp]
    \centering
    \begin{minipage}{0.49\linewidth}\centering
        \includegraphics[width=\linewidth]{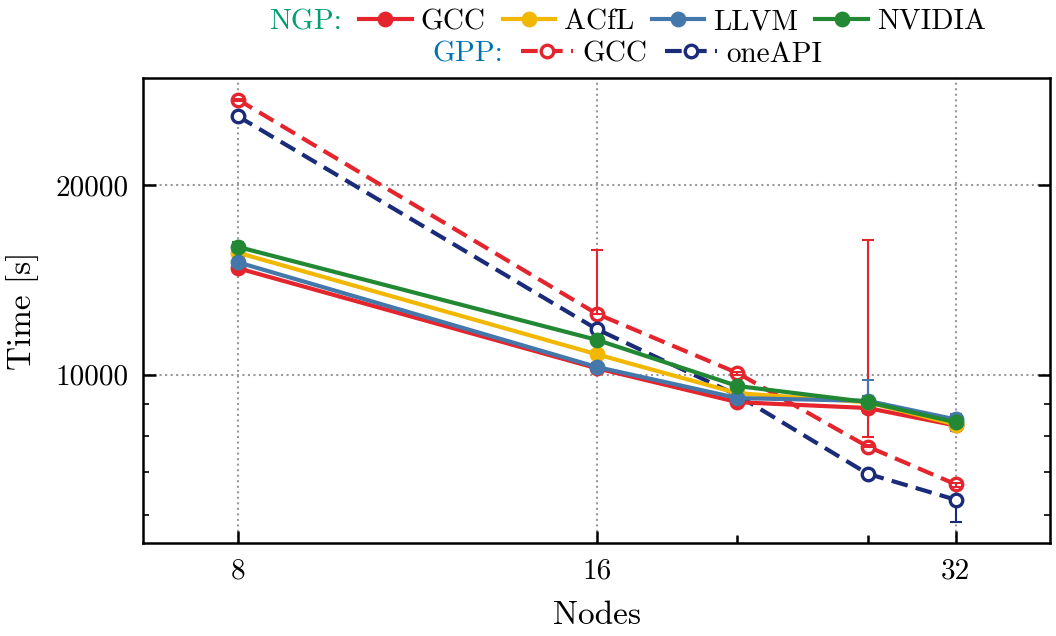}\\
        \small (a) Alya
    \end{minipage}\hfill
    \begin{minipage}{0.49\linewidth}\centering
        \includegraphics[width=\linewidth]{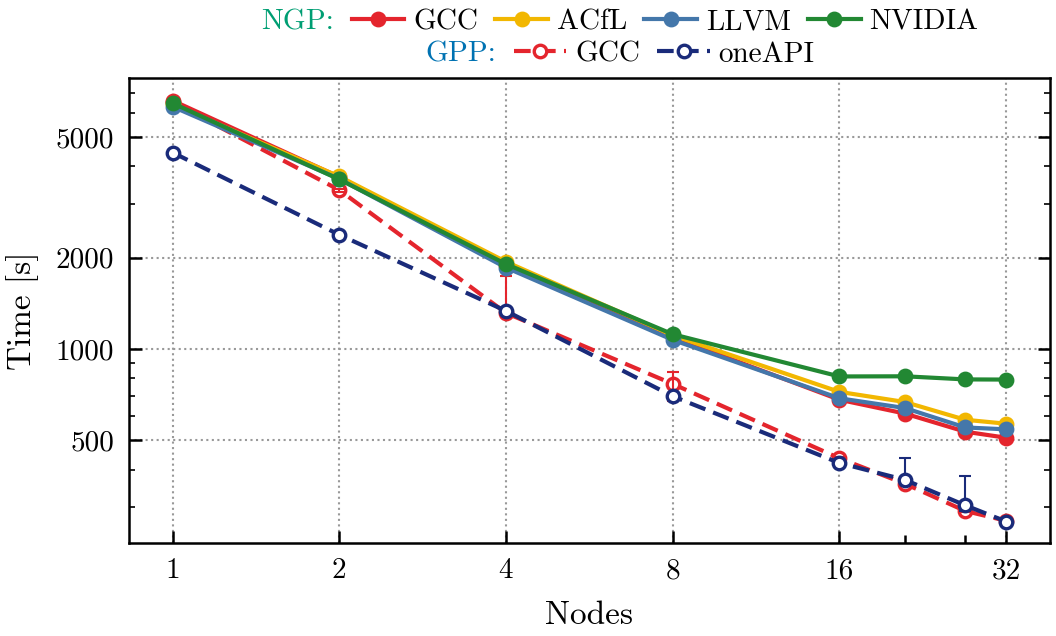}\\
        \small (b) GROMACS
    \end{minipage}\\[0.8em]
    \begin{minipage}{0.49\linewidth}\centering
        \includegraphics[width=\linewidth]{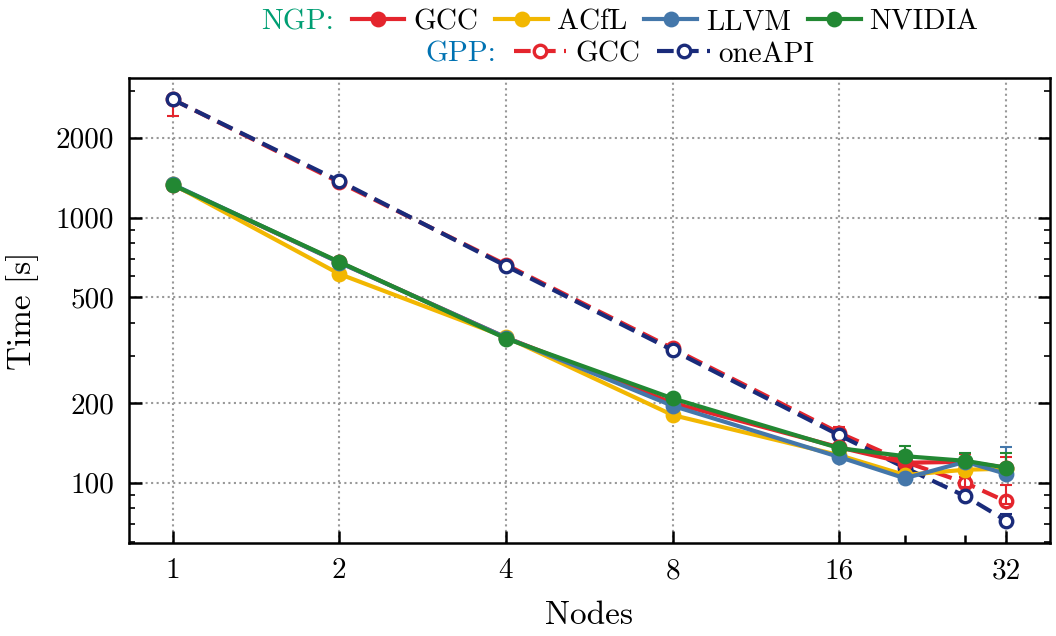}\\
        \small (c) OpenFOAM
    \end{minipage}\hfill
    \begin{minipage}{0.49\linewidth}\centering
        \includegraphics[width=\linewidth]{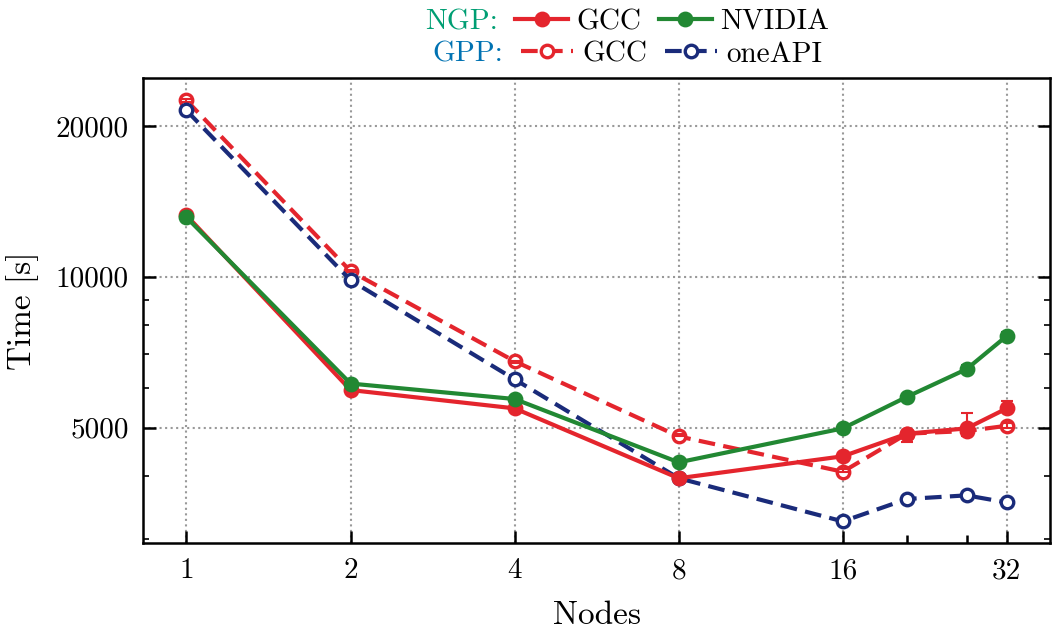}\\
        \small (d) Quantum ESPRESSO
    \end{minipage}
    \caption{Execution time with different compilers on NGP (GCC, ACfL, LLVM, NVIDIA) and GPP (GCC, oneAPI) as a function of the number of nodes: (a) Alya, (b) GROMACS, (c) OpenFOAM, (d) Quantum ESPRESSO. Both axes are logarithmic.}
    \label{fig:compilers}
\end{figure}

For a fair comparison, all application results in the previous sections use GCC on both partitions.
Figure~\ref{fig:compilers} complements them with the other compilers available on each partition, namely the Arm Compiler for Linux (ACfL), LLVM and the NVIDIA HPC SDK on NGP and Intel oneAPI on GPP.
For Quantum ESPRESSO, only the GCC and NVIDIA builds could be used on NGP, since the builds with ACfL and LLVM failed, which is in line with earlier evaluations of Grace that reported failing combinations of compiler and application~\cite{banchelli_nvidia_2024,green_evaluation_2025}.
The impact of the compiler depends strongly on the application and on the number of nodes.

For the two memory-bound codes, the choice of compiler matters little.
For Alya, all four compilers on NGP yield almost identical execution times, while on GPP the oneAPI build is consistently slightly faster than the GCC build, with the largest difference on 27 and 32 nodes (Figure~\ref{fig:compilers}a).
OpenFOAM shows almost no difference between the compilers on either partition, apart from small deviations at the highest node counts (Figure~\ref{fig:compilers}c).
Since the performance of these codes is limited mainly by the memory bandwidth, the generated code has only a minor influence on their execution time.

GROMACS and Quantum ESPRESSO, in contrast, react more sensitively to the compiler.
For GROMACS on GPP, the oneAPI build is 1.46 times faster than the GCC build on a single node, which runs at about the speed of NGP, until both builds converge at 4 nodes (Figure~\ref{fig:compilers}b).
Since the fastest NGP build, LLVM, needs 6,300\,s on one node, GPP with oneAPI runs GROMACS 1.42 times faster than NGP, so that the parity on one node reported in Section~\ref{sec:res_gromacs} holds only when both partitions use GCC.
On NGP, GCC, ACfL and LLVM perform alike at all node counts, whereas the NVIDIA build stops scaling from 16 nodes on and is 1.56 times slower than the GCC build on 32 nodes.
For Quantum ESPRESSO, both compilers start at a similar execution time on each partition, but the builds drift further apart as the number of nodes increases (Figure~\ref{fig:compilers}d).
On 32 nodes, the NVIDIA build on NGP is 1.40 times slower than the GCC build, whereas the oneAPI build on GPP is 1.42 times faster than its GCC counterpart.
A likely reason for this sensitivity is that both codes rely more heavily on the vector units, whose utilization depends on the code generated by the compiler.

On NGP, GCC is therefore a robust choice, as it stays within about 10\% of the fastest compiler for all four applications.
On GPP, in contrast, the oneAPI compiler can provide a substantial advantage for compute-intensive codes, with speedups of up to 1.46 for GROMACS and 1.42 for Quantum ESPRESSO over GCC.

\section{Discussion and Conclusions}
\label{sec:conclusion}

This paper asked whether the advantages that Grace shows at the component level, a higher memory bandwidth and a lower power draw, translate into a lower time and energy to solution for scientific applications.
We answered it on the two general-purpose partitions of MareNostrum~5, from micro-benchmarks to four applications running on up to 32 nodes, with the node energy of every run measured by the same monitoring framework.
The answer differs for energy and for time.
NGP needs less energy to solution than GPP on up to 16 nodes for all four applications, while GROMACS on 21 to 32 nodes and OpenFOAM on 32 nodes need a comparable energy on both partitions.
On the smallest node counts, NGP is also as fast as GPP or faster, but GPP scales better and is faster for all four applications on 32 nodes.

The micro-benchmarks predict the behavior of the applications on few nodes.
A Grace node sustains 2.2 times the STREAM bandwidth of a Sapphire Rapids node (Section~\ref{sec:res_mem}).
Accordingly, NGP runs Alya, OpenFOAM and Quantum ESPRESSO 1.7 to 2.1 times faster than GPP on their smallest node count.
GROMACS, which depends less on the memory bandwidth, runs in a similar time on both partitions on one node when both use GCC.
The micro-benchmarks do not predict the power of the applications on NGP, however.
On a full node, the FMA kernel and STREAM draw about the same power on NGP, about 490 and 450\,W.
The node power of NGP therefore does not separate compute-bound from memory-bound work, unlike on GPP, where STREAM draws about 200\,W more than the FMA kernel.
Alya and OpenFOAM even draw between 536 and 587\,W on NGP, more than either kernel.

The micro-benchmarks also do not predict the scaling over the network.
At large node counts, the communication efficiency is lower on NGP than on GPP for all four applications.
For OpenFOAM, for example, it drops from 0.91 on one node to 0.25 on 32 nodes, against 0.61 on GPP (Section~\ref{sec:res_openfoam}).
The point-to-point tests suggest a cause: for small messages, the latency of NGP is about 2.6\,$\mu$s against 1.5\,$\mu$s on GPP (Section~\ref{sec:res_net}).
For medium messages, the bandwidth of NGP is also lower, for example 7 against 14\,GB/s at 8\,KiB.
The collective tests do not point the same way, since \texttt{MPI\_Alltoall} on 32 nodes is faster on NGP than on GPP.
Tracing the message sizes and the MPI calls of each application would show which of these effects limits the scaling of NGP.

The energy results follow from a simple balance.
At equal node count, the energy to solution is proportional to the node power times the run time.
In the applications, a GPP node draws about 1.6 to 2.1 times the power of an NGP node, between 688 and 938\,W against 333 to 587\,W.
NGP therefore needs less energy as long as it is less than about 1.6 to 2.1 times slower than GPP.
GROMACS on 27 and 32 nodes reaches this limit, since GPP is 1.83 and 1.88 times faster while drawing about 1.8 times the power of NGP.
Where the energy of the two partitions is almost equal, as for GROMACS on 27 nodes and for OpenFOAM on 32 nodes, the comparison depends on which components the node power covers (Section~\ref{sec:limitations}).
Since the scaling gap grows with the number of nodes, GPP may become the more energy-efficient choice for these two applications beyond 32 nodes.

Part of the energy advantage of NGP comes from its lower base power.
With one active core, a GPP node already draws about 400\,W with the FMA kernel and 551\,W with STREAM, against about 150 and 162\,W on NGP (Sections~\ref{sec:res_fpu} and~\ref{sec:res_mem}).
The power of NGP also follows the work of its cores more closely.
When the load imbalance of Quantum ESPRESSO grows with the number of nodes, the node power of NGP drops from 455 to 333\,W, while GPP stays between 688 and 740\,W (Section~\ref{sec:res_qe}).
Cores that wait for others therefore cost less energy on NGP than on GPP.
The energy-delay product, which weighs energy against time, shows where this advantage ends.
GPP has the lower energy-delay product for GROMACS from 8 nodes on and for Alya and OpenFOAM on 32 nodes, while NGP has the lower value for Quantum ESPRESSO at every node count.

The CPU frequency is a much stronger lever for energy on NGP than on GPP (Section~\ref{sec:res_freq}).
On NGP, the energy efficiency of the FMA kernel peaks at 2.0\,GHz with 29.14\,\gflopsw, almost twice the value at the highest setting.
STREAM on NGP already reaches 581.9\,GB/s at 100\,MHz, more than GPP reaches at any frequency.
On GPP, the efficiency of the FMA kernel stays between 10.23 and 12.02\,\gflopsw from 1.5\,GHz up, while the memory bandwidth does not depend on the core frequency.
A lower frequency could therefore reduce the energy of memory-bound applications on NGP at a small cost in time.
We did not test this on the applications, but the energy policies of EAR, which already runs on both partitions, could exploit it.

The software stack can also change the picture.
For a vendor-neutral comparison, all application results use GCC on both partitions.
With Intel oneAPI, GPP runs GROMACS 1.46 times faster on one node and Quantum ESPRESSO 1.42 times faster on 32 nodes than with GCC (Section~\ref{sec:res_compiler}).
On NGP, GCC stays within about 10\% of the fastest compiler for all four applications, while the NVIDIA build is up to 1.56 times slower on 32 nodes.
For Alya and OpenFOAM, the compilers make a smaller difference on both partitions.
Users who move to NGP can therefore start with GCC, while on GPP the vendor compiler is worth testing for compute-intensive codes.

For users of MareNostrum~5, the choice of partition depends on the goal and on the scale of the run.
A memory-bound application that runs on few nodes finishes sooner and uses less energy on NGP.
An application that needs many nodes to reach a short time to solution runs faster on GPP, although it still needs less or a comparable energy on NGP up to the 32 nodes we tested.
Future work should trace the communication of the applications, test the CPU frequency and the energy policies of EAR on them and extend the runs beyond 32 nodes.

\subsection{Known Limitations}
\label{sec:limitations}

As regular users of a production supercomputer, we could not control or verify some details of the setup.
The most critical is the node power of NGP, which covers only the Grace CPU Superchip module (Section~\ref{sec:power}) and therefore leaves out the network adapter and the fans of the air-cooled chassis, which four nodes share.
Since NGP draws over 200\,W less than GPP per node in every workload, these components cannot change which partition draws less power.
They matter only where the energy of the two partitions is close: an extra 36\,W or less per NGP node would cancel the energy advantage of NGP for GROMACS on 8 nodes and on 21 to 32 nodes.
For OpenFOAM on 32 nodes, the threshold is 53\,W, while Alya and Quantum ESPRESSO keep their advantage up to at least 130\,W per node.
The cooling of the data center, liquid for GPP and air for NGP, is left out because it depends on the facility, not on the node.
The regulator loss included in the DRAM power of NGP affects only the breakdown by component, not the node energy.
The node power is averaged over 10\,s.
All runs last at least this long, except the FPU-$\mu$Kernel steps on GPP, which last 8 to 11\,s, so that each of their points rests on about one node-power sample (Section~\ref{sec:power}).

On the software part, GCC serves as a vendor-neutral baseline on both partitions, although in different versions: 14.2 on NGP and 12.3 on GPP.
Each application runs one input at a fixed problem size and we analyze only its MPI parallelization. Other inputs, problem sizes or parallelization strategies may change the balance between the partitions, since the compiler alone already changes the execution time by up to 1.56 times (Section~\ref{sec:res_compiler}).

\section*{Funding}
This research was funded by the European High Performance Computing Joint Undertaking (JU) and Spain, Germany, France, Portugal and the Czech Republic, grant agreement number 101143931 (POP3); by MICIU/AEI/10.13039/501100011033, grant number PCI2024-153419 (POP3); and by MICIU/AEI/10.13039/501100011033 and FEDER, UE, grant number PID2023-147979NB-C21 (ST4HPC).

\section*{Acknowledgments}
We thank the Operations team of the Barcelona Supercomputing Center for their support in running our experiments on MareNostrum~5 and the EAR team for their help with the energy measurements.
During the preparation of this manuscript, the authors used Claude (Anthropic, Claude Opus 5.5 model, through Claude Code) for drafting parts of the text from the authors' notes, editing, proofreading and formatting.
The authors have reviewed and edited the output and take full responsibility for the content of this publication.

\section*{Abbreviations}
\noindent
\begin{tabular}{@{}ll}
ACPI & Advanced Configuration and Power Interface\\
DRAM & Dynamic random-access memory\\
EAR & Energy Aware Runtime\\
EDP & Energy-delay product\\
FMA & Fused multiply-add\\
GPP & General Purpose Partition of MareNostrum~5\\
HPC & High-performance computing\\
IPMI & Intelligent Platform Management Interface\\
MPI & Message Passing Interface\\
NGP & Next Generation General Purpose Partition of MareNostrum~5\\
NUMA & Non-uniform memory access\\
OSU & Ohio State University\\
PCK & CPU package\\
POP & Performance Optimisation and Productivity\\
RAPL & Running Average Power Limit\\
SIMD & Single instruction, multiple data\\
SVE & Scalable Vector Extension\\
TALP & Tracking Application Live Performance\\
TDP & Thermal design power
\end{tabular}

\bibliographystyle{elsarticle-num}
\bibliography{refs}

\end{document}